\documentclass[11pt,a4paper]{article}
\usepackage[utf8]{inputenc}
\usepackage[T1]{fontenc}
\usepackage{amsmath,amssymb,amsthm}
\usepackage{stmaryrd}
\usepackage{graphicx}
\usepackage{booktabs}
\usepackage{placeins}
\usepackage{xcolor}
\usepackage[margin=1in]{geometry}
\usepackage[numbers,sort&compress]{natbib}
\usepackage{authblk}
\usepackage{hyperref}
\newcommand{\valDepositRadius}{\ensuremath{0.71}}
\newcommand{\valDepositRadiusPm}{\ensuremath{0.07}}
\newcommand{\valZnSteelRatioMinExp}{\ensuremath{-7}}
\newcommand{\valUnknownsMinMillions}{\ensuremath{0.6}}
\newcommand{\valUnknownsMaxMillions}{\ensuremath{1.9}}

\newcommand{\valTimeErrorRichardson}{\ensuremath{1.2}}

\newcommand{\valMeshChange}{\ensuremath{0.1}}

\newcommand{\valReconstructionMin}{\ensuremath{0.1}}
\newcommand{\valReconstructionMax}{\ensuremath{0.8}}
\newcommand{\valRefTrapRatio}{\ensuremath{8.8}}

\newcommand{\valStepCostMin}{\ensuremath{0.5}}
\newcommand{\valStepCostMax}{\ensuremath{20}}
\newcommand{\valStepCostMean}{\ensuremath{7.6}}
\newcommand{\valStepSims}{\ensuremath{160}}
\newcommand{\valStepCostTotalHundreds}{\ensuremath{12.2}}
\newcommand{\valWeightTopFiveShareRaw}{\ensuremath{98.9}}
\newcommand{\valWeightRatioRaw}{\ensuremath{1.2\times10^{4}}}
\newcommand{\valWeightTopFiveShareFloor}{\ensuremath{74.8}}
\newcommand{\valWeightRatioFloor}{\ensuremath{125}}
\newcommand{\valMedianScatterBare}{\ensuremath{0.274}}
\newcommand{\valMedianScatterLine}{\ensuremath{0.266}}
\newcommand{\valMedianScatterSmallCircle}{\ensuremath{0.270}}
\newcommand{\valSurrogateSims}{\ensuremath{2083}}

\newcommand{\valSurrogateErrorMin}{\ensuremath{9}}
\newcommand{\valSurrogateErrorMax}{\ensuremath{29}}
\newcommand{\valDecayDeviation}{\ensuremath{1.6}}
\newcommand{\valPairsBare}{\ensuremath{13}}
\newcommand{\valPairsLargeCircle}{\ensuremath{9}}

\newcommand{\valPairsFactor}{\ensuremath{480}}
\newcommand{\valPairsDiffMin}{\ensuremath{0.1}}
\newcommand{\valPairsDiffMax}{\ensuremath{3.0}}
\newcommand{\valPairsKMax}{\ensuremath{2000}}

\newcommand{\valKtPairsDiffMax}{\ensuremath{2.1}}

\newcommand{\valTestA}{\ensuremath{0.21}}

\newcommand{\valVerifiedDeffMin}{\ensuremath{5.2\times10^{-12}}}
\newcommand{\valVerifiedDeffMax}{\ensuremath{1.0\times10^{-11}}}

\newcommand{\valProfLowestB}{\ensuremath{4.5}}
\newcommand{\valProfLowestC}{\ensuremath{6.2}}

\newcommand{\valProfBPerm}{\ensuremath{1.9}}
\newcommand{\valProfCDip}{\ensuremath{0.3}}
\newcommand{\valProfCPerm}{\ensuremath{0.02}}
\newcommand{\valDeffLowerBound}{\ensuremath{5\times10^{-12}}}
\newcommand{\valDeffLowerBoundNext}{\ensuremath{7.2\times10^{-12}}}
\newcommand{\valDeffCrossBLo}{\ensuremath{5.0\times10^{-12}}}
\newcommand{\valDeffCrossBHi}{\ensuremath{7.2\times10^{-12}}}
\newcommand{\valDeffCrossCLo}{\ensuremath{7.2\times10^{-12}}}
\newcommand{\valDeffCrossCHi}{\ensuremath{1.0\times10^{-11}}}
\newcommand{\valProfCSecond}{\ensuremath{2.3}}
\newcommand{\valProfCDipDepth}{\ensuremath{1.95}}
\newcommand{\valSmallCircleStartTopDeff}{\ensuremath{2}}

\newcommand{\valTypeLargeCircleLowest}{\ensuremath{4.6}}

\newcommand{\valTypeBareLinePermCMax}{\ensuremath{0.04}}

\newcommand{\valDeffMaxLawB}{\ensuremath{1.0\times10^{-11}}}
\newcommand{\valDZnMaxLawB}{\ensuremath{2.4\times10^{-16}}}
\newcommand{\valDeffUpperLawB}{\ensuremath{1.3\times10^{-10}}}

\newcommand{\valTypeBarePermB}{\ensuremath{0.8}}
\newcommand{\valTypeLinePermB}{\ensuremath{2.5}}
\newcommand{\valTypeIntactMaxDropBC}{\ensuremath{0.5}}
\newcommand{\valProfLowestCircB}{\ensuremath{4.3}}
\newcommand{\valProfLowestCircC}{\ensuremath{5.4}}
\newcommand{\valDZnBestPerm}{\ensuremath{3.0\times10^{-15}}}
\newcommand{\valMisfitPermMin}{\ensuremath{0.09}}
\newcommand{\valMisfitPermMax}{\ensuremath{0.28}}
\newcommand{\valParityRsq}{\ensuremath{0.97}}
\newcommand{\valParityPoints}{\ensuremath{96}}
\newcommand{\valParityWithinN}{\ensuremath{91}}

\newcommand{\valMisfitLawBMin}{\ensuremath{0.26}}
\newcommand{\valMisfitLawBMax}{\ensuremath{0.36}}

\newcommand{\valLogLikDiffB}{\ensuremath{2.2}}
\newcommand{\valLogLikThresholdFive}{\ensuremath{5.5}}
\newcommand{\valLogLikThresholdFiveEdge}{\ensuremath{3.7}}
\newcommand{\valStartIntact}{\ensuremath{15}}
\newcommand{\valStartLoIntact}{\ensuremath{8}}
\newcommand{\valStartHiIntact}{\ensuremath{24}}
\newcommand{\valRiseIntact}{\ensuremath{949}}
\newcommand{\valSigmaCIntact}{\ensuremath{0.23}}

\newcommand{\valSigmaBIntact}{\ensuremath{0.27}}
\newcommand{\valStartBare}{\ensuremath{7}}
\newcommand{\valStartLoBare}{\ensuremath{0}}
\newcommand{\valStartHiBare}{\ensuremath{11}}
\newcommand{\valRiseBare}{\ensuremath{31.6}}
\newcommand{\valSigmaCBare}{\ensuremath{0.28}}

\newcommand{\valSigmaBBare}{\ensuremath{0.34}}
\newcommand{\valStartLine}{\ensuremath{6}}
\newcommand{\valStartLoLine}{\ensuremath{3}}
\newcommand{\valStartHiLine}{\ensuremath{9}}
\newcommand{\valRiseLine}{\ensuremath{48}}
\newcommand{\valSigmaCLine}{\ensuremath{0.09}}

\newcommand{\valSigmaBLine}{\ensuremath{0.26}}
\newcommand{\valStartSmallCircle}{\ensuremath{0}}
\newcommand{\valStartLoSmallCircle}{\ensuremath{0}}
\newcommand{\valStartHiSmallCircle}{\ensuremath{8}}
\newcommand{\valRiseSmallCircle}{\ensuremath{57.7}}
\newcommand{\valSigmaCSmallCircle}{\ensuremath{0.27}}

\newcommand{\valSigmaBSmallCircle}{\ensuremath{0.31}}
\newcommand{\valStartLargeCircle}{\ensuremath{0}}
\newcommand{\valStartLoLargeCircle}{\ensuremath{0}}
\newcommand{\valStartHiLargeCircle}{\ensuremath{2}}
\newcommand{\valRiseLargeCircle}{\ensuremath{11.7}}
\newcommand{\valSigmaCLargeCircle}{\ensuremath{0.21}}

\newcommand{\valSigmaBLargeCircle}{\ensuremath{0.36}}

\newcommand{\valDetectMeasFromIntact}{\ensuremath{17.0}}
\newcommand{\valDetectMeasToIntact}{\ensuremath{20.8}}

\newcommand{\valDetectMeasFromBare}{\ensuremath{7.0}}
\newcommand{\valDetectMeasToBare}{\ensuremath{10.7}}

\newcommand{\valDetectMeasFromSmallCircle}{\ensuremath{1.0}}
\newcommand{\valDetectMeasToSmallCircle}{\ensuremath{6.6}}

\newcommand{\valDetectMeasFromLargeCircle}{\ensuremath{2.0}}
\newcommand{\valDetectMeasToLargeCircle}{\ensuremath{6.7}}

\newcommand{\valDetectPermBIntact}{\ensuremath{12.8}}

\newcommand{\valDetectPermBBare}{\ensuremath{2.5}}

\newcommand{\valDetectLawBSmallCircle}{\ensuremath{7.9}}

\newcommand{\valPhiHundredIntact}{\ensuremath{0.09}}
\newcommand{\valDeffRatioPermLawB}{\ensuremath{13}}

\newcommand{\valDZnLowGapPerm}{\ensuremath{3.6}}

\newcommand{\valDZnLowGapKeptMin}{\ensuremath{3.5}}
\newcommand{\valDZnLowGapKeptMax}{\ensuremath{5.1}}
\newcommand{\valDZnHighGapKeptMax}{\ensuremath{0.02}}

\newcommand{\valLooMin}{\ensuremath{0.10}}
\newcommand{\valLooMax}{\ensuremath{0.28}}
\newcommand{\valLooDeff}{\ensuremath{3\times10^{-10}}}

\newcommand{\valDecayGainPerm}{\ensuremath{0.2}}
\newcommand{\valDecayGainMax}{\ensuremath{1.7}}
\newcommand{\valDecayThreshold}{\ensuremath{9.2}}

\newcommand{\valThresholdTwo}{\ensuremath{3.0}}
\newcommand{\valDecayThresholdEdge}{\ensuremath{7.5}}
\newcommand{\valThresholdOneEdge}{\ensuremath{1.35}}

\newcommand{\valDecayExclTauMax}{\ensuremath{56}}

\newcommand{\valDecayExclLossMin}{\ensuremath{90}}

\newcommand{\valSeCrossCLo}{\ensuremath{1\times10^{-11}}}
\newcommand{\valSeCrossCHi}{\ensuremath{3\times10^{-11}}}

\newcommand{\valSeGainB}{\ensuremath{5.6}}

\newcommand{\valNoiseWorstTypeMax}{\ensuremath{0.1}}
\newcommand{\valNoiseWorstSum}{\ensuremath{0.5}}

\newcommand{\valLagPermHours}{\ensuremath{0.7}}
\newcommand{\valStartZeroBelowBare}{\ensuremath{1.0}}
\newcommand{\valStartZeroBelowLine}{\ensuremath{3.6}}
\newcommand{\valLargeCircleDropPct}{\ensuremath{16}}
\newcommand{\valLargeCirclePeakHours}{\ensuremath{54}}
\newcommand{\valLargeCircleLastHours}{\ensuremath{96}}

\newcommand{\valRhoStartBareMin}{\ensuremath{1.0}}

\newcommand{\valRhoStartLineMin}{\ensuremath{2.9}}
\newcommand{\valRhoStartLineMax}{\ensuremath{3.7}}
\newcommand{\valBandCutMin}{\ensuremath{8}}
\newcommand{\valBandCutMax}{\ensuremath{42}}
\newcommand{\valIntactDropOutHours}{\ensuremath{46}}
\newcommand{\valMapTimeSpreadOther}{\ensuremath{3}}
\newcommand{\valMapTimeSpreadLine}{\ensuremath{12}}
\newcommand{\valMapTimeSdLossLine}{\ensuremath{15}}

\newcommand{\valPeakDropIntact}{\ensuremath{70}}

\newcommand{\valPeakDropBare}{\ensuremath{64}}
\newcommand{\valPeakDropLine}{\ensuremath{150}}

\newcommand{\valPeakDropSmallCircle}{\ensuremath{78}}

\newcommand{\valPeakDropLargeCircle}{\ensuremath{68}}

\newcommand{\valOnsetLineFirst}{\ensuremath{6.2}}
\newcommand{\valOnsetLineFirstBefore}{\ensuremath{2.0}}
\newcommand{\valOnsetLineFirstDropBefore}{\ensuremath{17}}
\newcommand{\valOnsetLineFirstDropAfter}{\ensuremath{134}}
\newcommand{\valOnsetLineSecond}{\ensuremath{7.7}}
\newcommand{\valOnsetLineSecondBefore}{\ensuremath{4.1}}
\newcommand{\valOnsetLineSecondDropBefore}{\ensuremath{20}}
\newcommand{\valOnsetLineSecondDropAfter}{\ensuremath{98}}
\newcommand{\valOnsetCutFirst}{\ensuremath{42}}
\newcommand{\valOnsetCutSecond}{\ensuremath{27}}
\newcommand{\valOnsetBareFirstMin}{\ensuremath{6.6}}
\newcommand{\valOnsetBareFirstMax}{\ensuremath{9.9}}

\newcommand{\valBandTotalMisfitMin}{\ensuremath{0.30}}
\newcommand{\valBandTotalMisfitMax}{\ensuremath{0.37}}
\newcommand{\valBandTotalMisfitLargeCircle}{\ensuremath{1.16}}

\newcommand{\valLargeCircleLatePub}{\ensuremath{0.84}}
\newcommand{\valLargeCircleLateRawMin}{\ensuremath{0.38}}
\newcommand{\valLargeCircleLateRawMax}{\ensuremath{0.51}}

\newcommand{\valIntactMisfitSlowZn}{\ensuremath{0.26}}

\newcommand{\valIntactStartHiSlowZn}{\ensuremath{17}}
\newcommand{\valIntactMisfitFastZn}{\ensuremath{0.24}}
\newcommand{\valIntactStartFastZn}{\ensuremath{12}}
\newcommand{\valIntactStartLoFastZn}{\ensuremath{4}}
\newcommand{\valIntactStartHiFastZn}{\ensuremath{21}}

\newcommand{\valIntactMisfitLocal}{\ensuremath{0.23}}
\newcommand{\valIntactStartLocal}{\ensuremath{17}}
\newcommand{\valIntactStartLoLocal}{\ensuremath{10}}
\newcommand{\valIntactStartHiLocal}{\ensuremath{26}}

\newcommand{\valIntactPerAreaFastLo}{\ensuremath{0.89}}
\newcommand{\valIntactPerAreaFastHi}{\ensuremath{1.47}}
\newcommand{\valIntactPerAreaSlowLo}{\ensuremath{1.24}}
\newcommand{\valIntactPerAreaSlowHi}{\ensuremath{3.52}}
\newcommand{\valIntactTotalFastLo}{\ensuremath{0.49}}
\newcommand{\valIntactTotalFastHi}{\ensuremath{0.81}}
\newcommand{\valIntactTotalSlowLo}{\ensuremath{0.69}}
\newcommand{\valIntactTotalSlowHi}{\ensuremath{1.95}}

\newcommand{\valIntactAreaModel}{\ensuremath{1.77}}
\newcommand{\valLargeCircleAreaModel}{\ensuremath{3.19}}
\newcommand{\valZnFillHoursSlow}{\ensuremath{68}}
\newcommand{\valZnFillHoursFast}{\ensuremath{6.8}}
\newcommand{\valIntactMeasRatioLast}{\ensuremath{0.72}}
\newcommand{\valIntactMeasRatioLastRawLo}{\ensuremath{1.0}}
\newcommand{\valIntactMeasRatioLastRawHi}{\ensuremath{2.6}}
\newcommand{\valIntactMeasRatioPeak}{\ensuremath{0.25}}
\newcommand{\valLargeCirclePeakHour}{\ensuremath{54}}
\newcommand{\valIntactLastHour}{\ensuremath{97}}
\newcommand{\valLargeCircleLastHour}{\ensuremath{96}}

\newcommand{\valIntactFasterZnMisfitDiff}{\ensuremath{0.001}}
\newcommand{\valIntactFasterZnEntryDiff}{\ensuremath{3}}
\newcommand{\valRiseIntactRecordRatio}{\ensuremath{9}}
\newcommand{\valIntactTotalDeffThreeLo}{\ensuremath{0.7}}
\newcommand{\valIntactTotalDeffThreeHi}{\ensuremath{0.9}}
\newcommand{\valIntactLocalShapeDiff}{\ensuremath{1.1}}
\newcommand{\valIntactDetectAtOnceFastZn}{\ensuremath{6.3}}
\newcommand{\valIntactDetectAtOnceLocal}{\ensuremath{1.8}}
 \newcommand{\textval}[1]{{\renewcommand{\ensuremath}[1]{##1}#1}}%

\numberwithin{equation}{section}
\numberwithin{figure}{section}
\numberwithin{table}{section}
\newtheoremstyle{remarkstyle}{6pt}{6pt}{\normalfont}{}{\bfseries}{.}{0.5em}%
{\thmname{#1} \thmnumber{#2}\thmnote{ (#3)}}
\theoremstyle{remarkstyle}
\newtheorem{remark}{Remark}[section]

\graphicspath{{./}}
\newcommand{\jump}[1]{\llbracket #1 \rrbracket}
\newcommand{\wavg}[1]{\{\!\!\{ #1 \}\!\!\}_{\omega}}
\newcommand{\Deff}{D_{\mathrm{eff}}}
\newcommand{\DZn}{D_{\mathrm{Zn}}}
\newcommand{\kout}{k_{\mathrm{out}}}
\newcommand{\unit}[1]{\,\mathrm{#1}}
\newcommand{\dd}{\,\mathrm{d}}

\begin{document}
	\title{Hydrogen uptake of zinc-coated steel during atmospheric corrosion: A
		diffusion--trapping model calibrated on scanning Kelvin probe measurements}
	\author[1]{Stefano Piccardo\thanks{Corresponding author: stefano.piccardo@rmit.edu.au}}
	\author[2]{Rafel Perell\'o i Ribas}
	\author[3]{Darja Rudomilova}
	\author[3]{Tom\'a\v{s} Pro\v{s}ek}
	\author[4]{Ivan S. Cole}
	\affil[1]{RMIT Europe, RMIT University, Barcelona, Spain}
	\affil[2]{Barcelona Supercomputing Center (BSC), Barcelona, Spain}
	\affil[3]{Department of Metallic Construction Materials, Technopark Kralupy,
		University of Chemistry and Technology Prague, N\'am. G. Karse 7/2, %
		278~01 Kralupy nad Vltavou, Czech Republic} %
	\affil[4]{School of Engineering, The Australian National University,
		Canberra ACT 2600, Australia} %
	\date{}
	\maketitle
	
	\begin{abstract}
		Scanning Kelvin probe (SKP) maps reveal where and how much hydrogen
			emerges from corroding steel, but what do they tell us about when hydrogen
			enters and how it moves in the steel? We calibrate a finite-element
			diffusion--trapping model against published SKP maps of zinc-coated
			dual-phase steel with an initially intact coating, a line defect, two
			circular defects or bare steel, under a chloride deposit in humid air. The
			SKP maps only bound the effective hydrogen diffusivity of the steel from below
			and cannot separate trapping from lattice diffusion. Given the permeation
			diffusivity of this steel, the model reproduces all five types within
			replicate scatter. Hydrogen then needs only
			$\valLagPermHours\unit{h}$ to cross the sheet, so longer delays in the exit signal come from
			corrosion of the entry side, not from diffusion through the steel. Assuming
			instead entry from the moment the humidity is raised puts the
			diffusivity $\valDeffRatioPermLawB$ times below the permeation value. Entry
			starts at once at the circular defects and about
			$\valStartLine\unit{h}$ later at the line defect. Over $100\unit{h}$, an %
			initially intact coating admits in total about half or more of the hydrogen
			admitted by a $2\unit{mm}$ defect. For zinc, which takes in little hydrogen %
			in aqueous tests, an uptake this large points to local attack: pits through
			the coating, seen in cross-sections after $90\unit{h}$, expose steel %
			galvanically coupled to the surrounding zinc. The calibrated model places the start of
			entry through pits $\valIntactStartLoLocal$ to $\valIntactStartHiLocal\unit{h}$
			after the humidity is raised.
	\end{abstract}


	\section{Introduction}
	\label{sec:intro}
	
	Hydrogen transport in steel is governed by diffusion through the lattice and by
	the capture and release of hydrogen atoms at microstructural traps. A kinetic
	description of this process is provided by the model of McNabb and
	Foster~\cite{mcnabb_new_1963}, and its local-equilibrium limit corresponds to the model of
	Oriani~\cite{oriani_diffusion_1970}, where the trapped and the lattice
	populations are proportional and a single effective diffusivity remains; see
	also~\cite{krom_hydrogen_2000, hernandez_schneider_comparison_2026} for a
	comparison of the two formulations. When hydrogen is provided by the atmospheric
	corrosion of a zinc-coated sheet, the entry flux is not imposed by the
	experimentalist: it is set by the corrosion of the coating, it concentrates at
	coating defects at the steel/zinc boundary,
	and it varies in time with the wetting and activation of the
	surface and the formation of corrosion products~\cite{rudomilova_hydrogen_2025, tsuru_hydrogen_2005,
		sakairi_effect_2021, ajito_simultaneous_2019}. The entry also depends on the
	electrolyte. Under wet and dry cycles with a borate-buffered chloride
	solution, Sakairi and Takagi~\cite{sakairi_effect_2016} measured a
	significant permeation only where a scratch exposed the steel next to the
	zinc, and none through the initially intact coating or through ground steel. With the
	unbuffered chloride deposit of the measurements analysed in this work,
	hydrogen reaches the exit face both through the bare steel and through the initially intact coating. The hydrogen that permeates the
	sheet can be observed without an applied current by a scanning Kelvin probe
	(SKP) on the exit face, where the potential drop is related to the subsurface
	hydrogen concentration~\cite{evers_hydrogen_2013, nazarov_scanning_2016,
		schaller_spatial_2016, ootsuka_quantification_2023, vucko_quantification_2023}.
	
	The application motivating this work is the use of advanced high-strength
	steels in lightweight vehicle structures. Grades with an ultimate tensile strength above
	$1000\unit{MPa}$ are considered susceptible to embrittlement by the hydrogen %
	absorbed during production or during in-service
	corrosion~\cite{winzer_hydrogen_2016}, and the
	susceptibility increases with strength even for low hydrogen
	contents~\cite{park_mitigating_2024}. To assess the risk of embrittlement,
	it is necessary to know how much hydrogen enters the steel, how it diffuses and
	is trapped, and where it accumulates. SKP measurements show when hydrogen
	reaches the exit face and how the amount of hydrogen increases, but they do not separate these
	processes. A transport model links the measured signal to the entry, the
	diffusion and the trapping of hydrogen. In particular, a delay of the signal on the exit face may arise
	either from slow diffusion through the steel or from an entry that starts
	late.
	
	Calibrating such a model is difficult for three reasons. First, the trapping
	parameters are poorly constrained by permeation-type data. The analysis
	of~\cite{raina_analysis_2017} shows that, when the occupancy of the traps is
	low, permeation transients depend on the trap density and on the binding energy
	only through their combination in the effective diffusivity. The densities of reversible traps reported for steels range from $10^{18}$ to %
	$10^{32}\unit{m^{-3}}$~\cite{yang_numerical_2020}, so that not even their %
	order of magnitude is known in advance; estimates obtained from desorption
	spectra face similar difficulties~\cite{marrani_neural_2025}. Secondly, the SKP signal is relative:
	the conversion from potential to hydrogen content carries an unknown scale, the
	entry flux is not measured, and only two or three replicates are available for
	each specimen type. Moreover, the hydrogen amount extracted from a map
	counts only the parts of the map where the potential drop exceeds a limit
	chosen for each specimen, within a region drawn on each map, so
	that its time course may depend on these choices. Thirdly, the geometry of a sheet with a local coating defect
	is three-dimensional with a contrast of several decades between the
	diffusivities of zinc and steel, so that one forward simulation costs hours,
	whereas a calibration requires thousands of them. These three
	difficulties raise the same question before any parameter is quoted: which
	combinations of the parameters does the data set determine? In systems
	biology, where models have many parameters and few measurements, this question
	is addressed with the profile likelihood~\cite{raue_structural_2009}, and the
	data commonly constrain a few combinations of the parameters tightly while
	leaving the others almost free~\cite{gutenkunst_universally_2007}.
	
	Discontinuous Galerkin (dG) methods are attractive for diffusion problems with
	strongly heterogeneous coefficients~\cite{arnold_unified_2002, di_pietro_mathematical_2012}: they
	enforce the transmission conditions at the material interfaces weakly,
	through the numerical fluxes. In particular,
	the symmetric weighted interior penalty (SWIP) method, which uses
	diffusion-dependent averages and a harmonic-mean penalty at the interfaces, is
	robust with respect to the diffusivity contrast~\cite{ern_discontinuous_2008}. We use it here, since the diffusivity of the zinc coating is several decades smaller than that of the steel.
	Concerning the cost of the calibration, a polynomial surrogate of the
	parametric solution can replace the forward model inside the
	likelihood~\cite{marzouk_stochastic_2007, marzouk_stochastic_2009, stuart_inverse_2010}, and sparse-grid
	stochastic collocation~\cite{barthelmann_high_2000, nobile_sparse_2008}, with its adaptive and multi-index variants~\cite{haji-ali_multi-index_2016-1, jakeman_adaptive_2020}, keeps the number of
	simulations affordable. We use the vector-valued, adaptive sparse-grid
	framework of~\cite{perello_i_ribas_data_2025}, but only to search the parameter space: every
	curve and every misfit that we report is computed with the full dG solver.
	This is affordable because the model is linear in the entry flux: one
	simulation with an entry switched on at once, the step response, gives the
	signal of every time course of the entry by convolution.
	
	The measurements analysed here are
	those of~\cite{rudomilova_hydrogen_2025}, where dual-phase steel specimens with
	five states of the entry face, from an intact zinc coating to a bare surface,
	are exposed to a chloride deposit under controlled
	humidity and the exit face is mapped repeatedly by SKP; the potential maps are
	converted to hydrogen contents with the calibration
	of~\cite{ootsuka_quantification_2023}. A McNabb--Foster model was
	calibrated against electrochemical permeation curves
	in~\cite{winzer_hydrogen_2016}. There, each specimen is fitted
	separately by least squares: the lattice diffusivity is taken from the
	literature, and the density of the trap sites and the rates of trapping and
	release are adjusted. The authors observe that, when the measured curve is
	close to the solution of Fick's law, these three parameters cannot be
	determined separately. The curve fixes only one combination of them, which
	plays the role of an effective diffusivity.
	
	In the paper, we extend~\cite{winzer_hydrogen_2016} in three directions, while
	using the same McNabb--Foster description of the bulk. First, we fit the five
	specimen types together. The transport parameters of the steel and of the
	zinc are shared. Each specimen type has its own entry flux, with its own
	magnitude, start time, rise time and decay, and its own scale of the SKP signal.
	Points with a large scatter between replicates weigh less in the fit. The measured amounts are compared with the hydrogen content of the exit face computed by the model. 
	To check that the amounts do not depend on how the maps are processed, we
	also sum each raw map over its whole area, without any band limit. The two
	have the same time course within the scatter between replicates, except on
	the $2\unit{mm}$ defect after about $50\unit{h}$, where the total falls while %
	the amounts stay near their peak.
	Second, we answer the question raised above: %
	which parameters do the measurements fix? To this aim, we scan the effective
	diffusivity of the steel and, at each value, refit all the other parameters.
	This profile likelihood requires $\valStepSims$ runs of the full solver. The
	hydrogen content computed by the model depends on the steel only through
	its effective diffusivity, and on the coating only through the diffusivity
	of zinc. The measurements bound
	the effective diffusivity only from below. Third, we show that, with the effective diffusivity measured by
	permeation on the same steel, the delay before
	hydrogen appears on the exit face is set by the entry, and not by
	diffusion through the steel. With this value, the model reproduces the five specimen types
	within the scatter between replicates. At the two circular defects, the entry then starts at once, or at most a few hours after the humidity is raised. At the line defect, it starts hours after the humidity is raised, and the raw maps show the area of low potential, where hydrogen leaves the exit face, appearing between two consecutive maps. On bare steel, a late start and a slow rise of the entry fit equally well.
	On the intact coating, the measurements cannot separate a late start of the
	entry from slow diffusion through the zinc. Comparing its entry with
	that of the $2\unit{mm}$ defect and with tests reported in the literature, %
	we argue that local attack of the coating down to the steel is the more likely path.
	
	The paper is organized as follows. Section~\ref{sec:model} describes the
	experimental setting and the model problem. Section~\ref{sec:dg} is devoted to
	the dG discretization. Section~\ref{sec:calibration}
	describes how the model is compared with the data and how its parameters are calibrated. Section~\ref{sec:results} presents the results and discusses the significance of the model and its future use, and conclusions are drawn in
	Section~\ref{sec:conclusions}. This work is restricted to the transport
	problem: the magnitude and the time course of the entry flux are
	fitted for each specimen type, and the electrochemistry that sets them
	is not modelled.

	\section{Model problem}
	\label{sec:model}
	
	In this section, we first describe the experiment
	of~\cite{rudomilova_hydrogen_2025} and the data extracted from it, and we then
	state the model problem used to describe it.
	
	\subsection{Experimental setting}
	\label{sec:experiment}
	
	The specimens are $23\unit{mm}\times 23\unit{mm}$ sheets of DP1000 dual-phase %
	steel, with an ultimate tensile strength of $980\unit{MPa}$ and a thickness of %
	$0.8\unit{mm}$, produced on an industrial continuous hot-dip galvanizing line %
	with a zinc coating of $7\unit{\mu m}$ on each side~\cite{rudomilova_hydrogen_2025}. %
	The maximum contents of the alloying elements are $0.20$ C, $1$ Si, $2.9$ Mn, %
	$0.08$ P, $0.015$ S, $2$ Al, $1.4$ Cr\,+\,Mo, $0.15$ Nb\,+\,Ti, $0.2$ V and $0.005$ B, %
	in wt\,\%~\cite{rudomilova_hydrogen_2025}.
	On the exit side, the coating of the coated specimens is removed, and the exit faces of all the specimens are then ground in the same way, with abrasive papers from P180 to P1200; the specimen is then exposed for $24\unit{h}$ to air at $55\,\%$ %
	relative humidity, which forms a reproducible oxide layer acting as the
	hydrogen detection layer~\cite{stoulil_electrochemical_2015,vucko_hydrogen_2022}.	
	Five specimen types are considered, according to the
	state of the entry side: an initially intact coating, a bare steel surface, a line defect
	of width $0.5\unit{mm}$, a circular defect of diameter $0.5\unit{mm}$, and a %
	circular defect of diameter $2\unit{mm}$. The defects are milled in the %
	coating. A droplet of $1\unit{\mu L}$ of $0.1\unit{M}$ NaCl is deposited on the %
	entry face and dried, which leaves a deposit of area $1.6\pm0.3\unit{mm^2}$ with %
	a chloride load of $2.2\pm0.4\unit{g\,m^{-2}}$. The entry side is exposed to dry %
	air for $24\unit{h}$, and its relative humidity is then raised to $85\,\%$. The %
	instant at which the humidity is raised defines the origin of time, $t=0$, both for the computations and for
	the measurements. The starting times of the maps and the times of first
	detection reported below are counted from it. No current is applied, so that the hydrogen entry is
	controlled by corrosion. The exit side is kept at about $40\,\%$ relative %
	humidity, and all the measurements are performed at $22\pm1\unit{^\circ C}$. %
	
	The exit face is mapped back-to-back by an SKP from Wicinski \& Wicinski GbR
	equipped with a Ni probe of diameter $170\unit{\mu m}$, with a step of %
	$40\unit{\mu m}$ over an area of $9\unit{mm}\times4\unit{mm}$ %
	($9\unit{mm}\times5\unit{mm}$ for the circular defects). The duration of one %
	map differs between the specimen types and, to a lesser extent, between the
	specimens of one type. Its median over all the maps is $3.7$, $3.6$, $4.0$, $4.6$ and $4.6\unit{h}$ for the intact coating, %
	the bare steel, the line defect, the $0.5\unit{mm}$ defect and the %
	$2\unit{mm}$ defect, respectively; hereafter, the index $j\in\{1:5\}$ refers to %
	the specimen types in this order. In the observation operator of
	Section~\ref{sec:misfit}, we use windows close to the longest maps of each
	type,
	\begin{equation}
		(w_j)_{j\in\{1:5\}} := (3.8,\ 3.7,\ 4.4,\ 5.6,\ 4.7)\unit{h}. %
		\label{eq:scan_durations}
	\end{equation}
	The record comprises three specimens of each type, except for the $2\unit{mm}$ %
	defect, for which it comprises two.
	
	Each map is converted to a hydrogen amount as
	in~\cite{rudomilova_hydrogen_2025}.\footnote{The hydrogen amounts published
		in~\cite{rudomilova_hydrogen_2025} (Fig.~8 and Table~2) are smaller than those %
		of~\eqref{eq:hydrogen_amount} by the constant factor $61\,133$: in the published %
		conversion, the density of steel divides instead of multiplying, and the
		molar mass of hydrogen is missing. The shapes of the curves, the scatter
		relative to the mean and all the times are unaffected. The amounts used here
		are the corrected ones. A correction of~\cite{rudomilova_hydrogen_2025}
		has been requested from the journal.} The potential drop $\Delta\Phi$ is
	converted to a subsurface concentration by the semi-logarithmic calibration
	of~\cite{ootsuka_quantification_2023},
	\begin{equation}
		\log_{10} c\,[\mathrm{ppm}] = 5.44\,\Delta\Phi\,[\mathrm{V}] - 2.27, %
		\label{eq:ootsuka}
	\end{equation}
	where $c$ is a mass fraction in parts per million. Each map is divided into
	bands of potential drop, chosen for each specimen
	in~\cite{rudomilova_hydrogen_2025}; on one of the bare steel specimens, for
	instance, they are delimited by drops of $65$, $55$, $45$, $35$, $25$, $15$ and $10\unit{mV}$. The %
	drop is taken with respect to the potential of the surrounding area, and the
	areas of the bands are measured within a region drawn by hand around the
	hydrogen spot on each map, that is, the area of the exit face where hydrogen lowers the potential. The hydrogen amount of one map is
	\begin{equation}
		H := 10^{-6}\,\frac{d\rho}{M_{\mathrm H}}\sum_{k} c(\Delta\Phi_k)\,A_k, %
		\label{eq:hydrogen_amount}
	\end{equation}
	where the sum runs over the bands, $A_k$ is the area of the $k$-th band and
	$\Delta\Phi_k$ its limit, $d := 8\unit{\mathring{A}}$ is the assumed depth of the probed layer, $\rho$ is the %
	density of steel and $M_{\mathrm H}$ the molar mass of hydrogen. Areas with a
	smaller drop than the lowest limit do not count, and this lowest limit lies
	between $\valBandCutMin$ and $\valBandCutMax\unit{mV}$ depending on the
	specimen. On one specimen of the intact coating, the band limits change from
	map to map. The calibration~\eqref{eq:ootsuka} was obtained under a uniform
	entry; to compare entries concentrated at a few sites, the
	processing~\eqref{eq:hydrogen_amount} of~\cite{rudomilova_hydrogen_2025}
	sums over the whole area where hydrogen lowers the potential.
	Remark~\ref{rem:bands} compares these amounts with a total computed from the
	raw maps without any band limit or drawn region.
	
	For the specimen type $j$, let $H_{i,r}^j$ be the hydrogen
	amount~\eqref{eq:hydrogen_amount} of the $i$-th map of the specimen $r$, and
	let $t_{i,r}^j$ be the starting time of this map. Each specimen is mapped repeatedly, and the $i$-th maps of the
	specimens of one type are averaged together. Their starting times differ
	by at most $\valMapTimeSpreadOther\unit{h}$, and by up to
	$\valMapTimeSpreadLine\unit{h}$ on the line defect, which accounts for only
	$\valMapTimeSdLossLine\,\%$ of its scatter. Let $R_i^j$ be the set of
	the specimens that have an $i$-th map, and $n_i^j$ their number. The data are
	the triples $(t_i^j, y_i^j, s_i^j)_{i\in\{1:N_j\}}$, with
	\begin{equation}
		t_i^j := \frac{1}{n_i^j}\sum_{r\in R_i^j} t_{i,r}^j, \qquad
		y_i^j := \frac{1}{n_i^j}\sum_{r\in R_i^j} H_{i,r}^j, \qquad
		s_i^j := \bigg(\frac{1}{n_i^j-1}\sum_{r\in R_i^j} %
		\big(H_{i,r}^j-y_i^j\big)^2\bigg)^{1/2}.
		\label{eq:data}
	\end{equation}
	Thus, $y_i^j$ and $s_i^j$ are amounts of hydrogen, in mol, and $s_i^j$
	measures the scatter between nominally identical specimens, not the
	instrument noise. A map is acquired line by line, so that its parts are
	measured at different times between $t_{i,r}^j$ and $t_{i,r}^j+w_j$. The
	value $y_i^j$ is thus an average over this interval, and not a value at the
	instant $t_i^j$,
	\begin{equation}
		y_i^j \approx \frac{1}{w_j}\int_{t_i^j}^{t_i^j+w_j} H^j(t)\dd t,
		\label{eq:data_window}
	\end{equation}
	where $H^j(t)$ is the hydrogen amount, averaged over the specimens, that a
	map acquired at once at the time $t$ would give. Accordingly, the model is
	averaged over the same interval in Section~\ref{sec:misfit};
	see~\eqref{eq:window}. The record of each specimen type starts with
	the first map that shows hydrogen on at least one specimen; the earlier maps,
	which show none, are not part of the data. We keep the maps started at
	$t\le 100\unit{h}$, which gives $(N_j)_{j\in\{1:5\}} = (23, 13, 20, 19, 21)$, %
	that is, 96 data points in total. Not every %
	point rests on three specimens: $16$ of the $23$ points of the intact coating %
	and $5$ of the $19$ points of the $0.5\unit{mm}$ defect rest on fewer. Two %
	points rest on a single specimen; for them, $s_i^j$ is taken from the
	neighbouring point. A specimen that shows no hydrogen yet enters the average with
	a zero amount. On the intact coating, for instance, one specimen shows
	hydrogen only from $34\unit{h}$, and another is mapped only up to %
	$\valIntactDropOutHours\unit{h}$, so that the later points average the other two.
	
	\subsection{Governing equations}
	\label{sec:equations}
	
\begin{figure}[t]
		\centering
		\includegraphics[width=\textwidth]{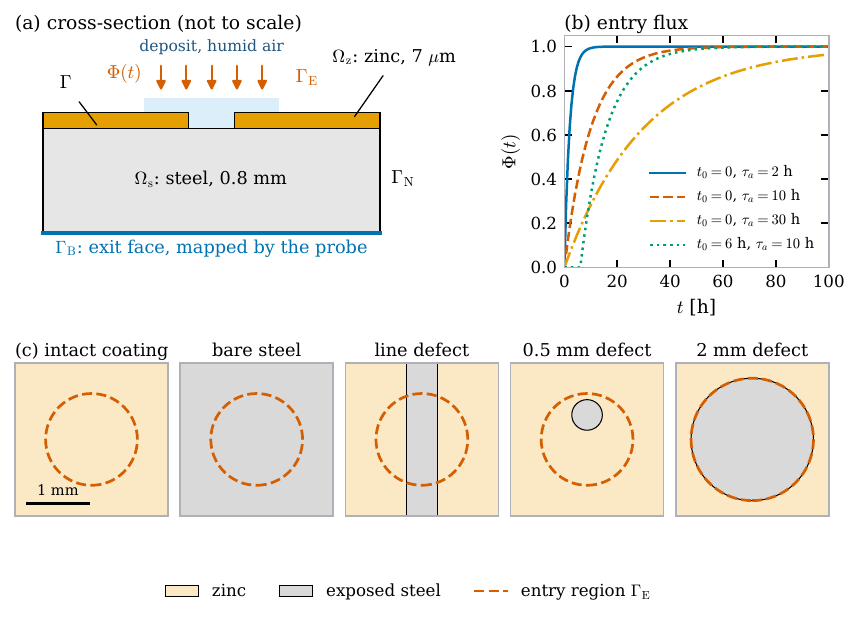}
		\caption{Model problem. (a) Cross-section of the specimen, not to scale: zinc
			coating $\Omega_{\mathrm z}$, steel sheet $\Omega_{\mathrm s}$, interface
			$\Gamma$, entry region $\Gamma_{\mathrm E}$ under the deposit, exit face
			$\Gamma_{\mathrm B}$ and remaining boundary $\Gamma_{\mathrm N}$. (b) Entry
			flux~\eqref{eq:entry_flux} without decay, $f_r=1$, for $t_0=0$ and $\tau_a\in\{2,10,30\}\unit{h}$, %
			and for $t_0=6\unit{h}$ and $\tau_a=10\unit{h}$. (c) Entry face %
			of the five specimen types, to scale; the dashed line delimits the entry
			region, a disc of radius $0.75\unit{mm}$, or the defect itself for the %
			$2\unit{mm}$ defect. For the $0.5\unit{mm}$ defect, the deposit is centred %
			$0.4\unit{mm}$ away from the defect.} %
		\label{fig:model}
	\end{figure}

	Let $\Omega := \Omega_{\mathrm s}\cup\Omega_{\mathrm z}\subset\mathbb{R}^3$ be
	the specimen, composed of the steel sheet $\Omega_{\mathrm s}$ and of the zinc
	coating $\Omega_{\mathrm z}$ on the entry side, and let $\Gamma :=
	\partial\Omega_{\mathrm s}\cap\partial\Omega_{\mathrm z}$ be their interface,
	oriented by the unit normal $n_\Gamma$ pointing from $\Omega_{\mathrm z}$ to
	$\Omega_{\mathrm s}$. The boundary $\partial\Omega$ is partitioned into the
	entry region $\Gamma_{\mathrm E}$, the exit face $\Gamma_{\mathrm B}$, and the
	remaining part $\Gamma_{\mathrm N}$; see Figure~\ref{fig:model}. The entry
	region is the part of the entry face covered by the deposit. For the first four
	specimen types, it is a disc of radius $0.75\unit{mm}$, including the walls of %
	the coating inside the disc, that is, the side faces of the zinc where the line
	defect and the $0.5\unit{mm}$ defect cut through it. This radius lies within the uncertainty of the %
	equivalent radius of the measured deposit, that is, the radius of a disc with
	the same area,
	$\valDepositRadius\pm\valDepositRadiusPm\unit{mm}$. For the $2\unit{mm}$ defect, the entry region is the %
	whole defect, of radius $1\unit{mm}$, with its wall. Indeed, at first %
	detection the hydrogen spot on the exit face is $3.5$ to $4\unit{mm}$ wide. %
	Diffusion through the sheet widens a spot by about the thickness of the
	sheet, $L_{\mathrm s}:=0.8\unit{mm}$, on each side. The measured width %
	therefore points to an entry over the whole defect, including its rim, rather than under the
	deposit alone. Within the defect, hydrogen enters mainly near the zinc/steel boundary at
	the rim, where the steel is covered with zinc corrosion
	products~\cite{rudomilova_hydrogen_2025}. On the $2\unit{mm}$ defect, however, the time course of the %
	exit signal, integrated over the exit face, depends little on how the entry is distributed
	(Remark~\ref{rem:distribution}), so that we take the entry uniform over the defect. The time interval is $J :=
	(0,T)$ with $T := 100\unit{h}$. %
	
	The unknowns are the concentration of lattice hydrogen $c_L$ and, in the steel,
	the concentration of trapped hydrogen $c_T$. The diffusivity $D$ is piecewise
	constant, with $D|_{\Omega_{\mathrm s}} := D_L$ and
	$D|_{\Omega_{\mathrm z}} := \DZn$. The model problem reads
	\begin{subequations}\label{eq:model}
		\begin{alignat}{2}
			\partial_t c_L + \partial_t c_T - \nabla\cdot(D_L\nabla c_L) &= 0
			&\quad&\text{in } \Omega_{\mathrm s}\times J, \label{eq:model_cl}\\
			\partial_t c_T - k_t c_L + k_d c_T &= 0
			&&\text{in } \Omega_{\mathrm s}\times J, \label{eq:model_ct}\\
			\partial_t c_L - \nabla\cdot(\DZn\nabla c_L) &= 0
			&&\text{in } \Omega_{\mathrm z}\times J, \label{eq:model_zn}\\
			\jump{c_L} = 0, \qquad \jump{D\nabla c_L}\cdot n_\Gamma &= 0
			&&\text{on } \Gamma\times J, \label{eq:model_jump}\\
			D\nabla c_L\cdot n &= q\,\Phi(t)
			&&\text{on } \Gamma_{\mathrm E}\times J, \label{eq:model_entry}\\
			D_L\nabla c_L\cdot n + \kout c_L &= 0
			&&\text{on } \Gamma_{\mathrm B}\times J, \label{eq:model_exit}\\
			D\nabla c_L\cdot n &= 0
			&&\text{on } \Gamma_{\mathrm N}\times J, \label{eq:model_neumann}\\
			c_L = 0, \qquad c_T &= 0
			&&\text{in } \Omega\times\{0\}, \label{eq:model_ic}
		\end{alignat}
	\end{subequations}
	where $k_t$ and $k_d$ are the trapping and release rates, $q>0$ is the
	amplitude of the entry flux and $\Phi$ its time course, given
	in~\eqref{eq:entry_flux}, $n$ is the unit
	outward normal to $\Omega$, and the jump across $\Gamma$ is defined as
	$\jump{a} := a|_{\Omega_{\mathrm z}} - a|_{\Omega_{\mathrm s}}$. For simplicity,
	the coating carries no traps, and no partition coefficient is introduced at
	the interface: the zinc enters the model through its diffusivity alone. Even
	this single parameter is only partly determined: on the intact coating, a
	smaller diffusivity of the zinc can be compensated by an earlier start of the
	entry (Section~\ref{sec:entry}). Further parameters of the coating,
	such as traps or a partition coefficient, would also act on the delay
	before hydrogen reaches the steel, and could therefore not be determined
	from these measurements either.
	The entry flux is uniform over $\Gamma_{\mathrm E}$; see
	Remark~\ref{rem:distribution}. It vanishes until a start
	time $t_0\ge0$ and then rises with the corrosion of the deposit, and may decay
	afterwards,
	\begin{equation}
		\Phi(t) := \begin{cases} 0, & t < t_0,\\
			\big(1 - \exp\big(-(t-t_0)/\tau_a\big)\big)\big(f_r + (1-f_r)\exp\big(-(t-t_0)/\tau_d\big)\big), & t\ge t_0, \end{cases}
		\label{eq:entry_flux}
	\end{equation}
	where $\tau_a$ is the rise time, $\tau_d$ the decay time and $f_r\in[0,1]$ the fraction
	of the flux that remains after the decay; see Figure~\ref{fig:model}(b). The
	decay allows the entry to weaken as the corrosion of the deposit slows down;
	$f_r=1$ gives an entry without decay. The case $t_0=0$, an entry that starts with
	the rise of the humidity, is the usual assumption; the start time allows for
	the hours that the corrosion may need before it produces hydrogen. The entry is
	imposed as a flux, since corrosion supplies hydrogen at a rate set by the
	cathodic reaction on the entry side. For an entry switched on at once, the time lag of a
	sheet, the classical measure of the delay of permeation, is then
	$L_{\mathrm s}^2/(2\Deff)$, three times longer than $L_{\mathrm s}^2/(6\Deff)$
	under a fixed concentration at the entry
	face~\cite[Section~4.3]{crank_mathematics_1975}: under a flux, the lag is
	the time needed to fill the sheet at the rate of the entry (Supplementary
	Material, Section~S1.1). The exit coefficient is written
	$\kout := \mathrm{Bi}\, D_L/\ell$, where the dimensionless number
	$\mathrm{Bi}$, a Biot number, measures how easily hydrogen leaves through the
	exit face, with the reference length $\ell := 0.8\unit{nm}$, equal to the depth $d$ of the layer probed by the SKP (Section~\ref{sec:experiment}). %
	
	The model is compared with the measured amounts through the hydrogen
	content of the exit face,
	\begin{equation}
		m(t) := \int_{\Gamma_{\mathrm B}} c_L(x,t)\dd\Gamma, \qquad t\in J;
		\label{eq:qoi}
	\end{equation}
	Remark~\ref{rem:bands} explains this choice.
	The model has two groups of parameters. The bulk parameters
	\begin{equation}
		\mu := (D_L, K, k_t, \DZn), \qquad K := k_t/k_d,
		\label{eq:mu}
	\end{equation}
	describe the steel and the coating, and are shared by the five specimen
	types; the exit coefficient $\mathrm{Bi}$ is fixed in Remark~\ref{rem:biot}.
	The entry parameters
	\begin{equation}
		\vartheta_j := (t_{0,j},\tau_{a,j},\tau_{d,j},f_{r,j}), \qquad j\in\{1:5\},
		\label{eq:theta}
	\end{equation}
	are the start time, the rise time, the decay time and the remaining fraction of the entry~\eqref{eq:entry_flux} of
	the specimen type $j$, and differ between the types. As shown in
	Remarks~\ref{rem:biot} and~\ref{rem:oriani} below, the bulk parameters can be
	reduced: the curve $m$ depends on $\mu$ only through
	\begin{equation}
		\mu^* := (\Deff, \DZn),
		\label{eq:mustar}
	\end{equation}
	where the effective diffusivity $\Deff$ is defined in~\eqref{eq:deff}.
	This reduction is verified in Section~\ref{sec:identifiability}. The entry
	parameters~\eqref{eq:theta}, four per specimen type, remain as they are.
	
	\begin{remark}[Units and amplitude]\label{rem:amplitude}
		The amplitude $q$ of the entry flux is in
		$\mathrm{mol\,m^{-2}\,s^{-1}}$, and $\Phi$ is dimensionless. Problem~\eqref{eq:model} is linear, so that $m$ is proportional to
		$q$. The
		measured hydrogen amount is compared with $\alpha_j m$, where the scale
		$\alpha_j$ of the specimen type $j$ collects $q$ and the conversion
		constants of Section~\ref{sec:experiment}. Hence, we set $q := 1$
		hereafter, and only the shape of $m$ in time is confronted with the data.
	\end{remark}
	
	\begin{remark}[Band amounts and total amount]\label{rem:bands}
		The amounts~\eqref{eq:hydrogen_amount} count the parts of each map where the
		potential drop exceeds a band limit, within a region drawn around the
		hydrogen spot: they depend on the extent of the spot, that is, on where
		hydrogen leaves the exit face. To reproduce this extent, a model must know
		where hydrogen enters, since the spot follows the entry sites. These sites
		are not known, and the model takes the entry uniform under the deposit
		(Remark~\ref{rem:distribution}). The hydrogen content of the exit face,
		$m$, depends much less on where hydrogen enters: for most specimen types,
		only the total entry flux matters (Remark~\ref{rem:distribution}). We
		therefore compare the measured amounts with $m$, after checking that they
		follow the time course of a total amount. To this aim, we convert every raw
		map pixel by pixel with~\eqref{eq:ootsuka}, subtract the value
		of~\eqref{eq:ootsuka} at zero drop, and sum over the whole map, with no band
		limit and no drawn region; we call the result the total of the raw maps
		(Supplementary Material, Section~S7). At the best scale, the
		time course of this total differs from that of the
		amounts~\eqref{eq:hydrogen_amount} by $\valBandTotalMisfitMin$ to $\valBandTotalMisfitMax$ in the units of the
		misfit~\eqref{eq:sigma} on four specimen types, that is, by less than the
		scatter between replicates. On the $2\unit{mm}$ defect, it differs by $\valBandTotalMisfitLargeCircle$: %
		after about $50\unit{h}$, the total falls to $\valLargeCircleLateRawMin$ to $\valLargeCircleLateRawMax$ of its peak, depending on %
		the reference of the potential, whereas the
		amount~\eqref{eq:hydrogen_amount} stays at $\valLargeCircleLatePub$ of its own peak.
	\end{remark}
	
	\begin{remark}[Distribution of the entry]\label{rem:distribution}
		The entry flux is taken to be uniform over $\Gamma_{\mathrm E}$, the region
		under the deposit, because the sites where corrosion produces hydrogen in
		this region are not known~\cite{rudomilova_hydrogen_2025}. Predicting them
		would require a model of the corrosion, which is beyond the scope of this
		work. For most specimen types, this assumption matters little for $m$.
		Hydrogen that enters at one site spreads sideways while it crosses the
		sheet, but none leaves through the lateral faces of the specimen, and the
		exit condition~\eqref{eq:model_exit} is the same over the whole exit face.
		Suppose that the sheet and its coating are the same everywhere in the plane
		of the sheet. Integrating~\eqref{eq:model} over this plane then gives a
		one-dimensional problem through the thickness, whose only input is the
		total entry flux.
		The time course of $m$ then does not depend on where hydrogen enters, and
		the total entry flux is absorbed by the scale $\alpha_j$
		(Remark~\ref{rem:amplitude}). This holds for the intact coating and the bare
		steel. It holds nearly for the $2\unit{mm}$ defect, where hydrogen enters the %
		steel directly and the surrounding zinc, much less diffusive, takes up little
		of it. For the line defect and the $0.5\unit{mm}$ defect, instead, part of %
		the entry region lies on the zinc, where hydrogen diffuses several decades
		more slowly than in the steel. The share of the entry that crosses the zinc
		then changes the time course of $m$, and the fitted entry depends on the
		assumption.
	\end{remark}
	
	\begin{remark}[Response to an arbitrary entry]\label{rem:step}
		Problem~\eqref{eq:model} is linear, its coefficients do not depend on time,
		and it starts from rest. Consider first the entry that starts at $t=0$
		at full strength, that is, $q=1$, $t_0=0$, $\tau_a\to0$ and $f_r=1$
		in~\eqref{eq:entry_flux}, so that $\Phi(t) = 1$ for all $t>0$. Let
		$c_L^{\mathrm{step}}$ be the solution of~\eqref{eq:model} for this entry. Its
		curve~\eqref{eq:qoi},
		\begin{equation}
			S(t) := \int_{\Gamma_{\mathrm B}} c_L^{\mathrm{step}}(x,t)\dd\Gamma,
			\qquad t\in J,
			\label{eq:step}
		\end{equation}
		is called the step response. Any other entry $\Phi$ can be seen as a sequence of small steps:
		between the times $s$ and $s+\mathrm{d}s$, the entry increases by
		$\Phi'(s)\dd s$. Each of these steps produces the step response, delayed by
		$s$ and multiplied by $\Phi'(s)\dd s$. By linearity, the curve $m$ produced
		by the entry $\Phi$ is the sum of these responses,
		\begin{equation}
			m(t) = \int_0^t S(t-s)\,\Phi'(s)\dd s, \qquad t\in J.
			\label{eq:duhamel}
		\end{equation}
		An integral of this form is called a convolution. Hence, one simulation per specimen type and per value of the bulk parameters
		gives the response to every start time, every rise time and every decay.
	\end{remark}
	
	\begin{remark}[Exit condition]\label{rem:biot}
		The rate at which hydrogen leaves the exit face through its oxide is not
		known. Over the range explored by the surrogate,
		$\mathrm{Bi}\in[10^{-2},10^{2}]$ (Supplementary Material, Table~S9.1), %
		the exit face acts as a sink: it resists the exit much less than the sheet
		resists diffusion. The curve $m$ is then inversely proportional to
		$\mathrm{Bi}$, and this factor is absorbed by $\alpha_j$, as the amplitude
		$q$ in Remark~\ref{rem:amplitude} (Supplementary Material,
		Section~S1.2). Hereafter, we use $\mathrm{Bi} := 1$.
	\end{remark}
	
	\begin{remark}[Response of the detection oxide]\label{rem:oxide}
			The model gives the flux of hydrogen through the exit face, which is
			proportional to $m$. The SKP does not measure this flux directly: it
			measures the potential of the iron oxide on the exit face. The hydrogen that
			leaves the steel reduces part of the Fe(III) of this oxide to Fe(II), and
			oxygen from the air oxidizes it back. When the potential is stable, the
			two reactions balance, and the potential follows the
			flux~\cite{vucko_hydrogen_2022}. When the flux falls, however, the oxide
			recovers only over hours to days~\cite{vucko_hydrogen_2022,
				rudomilova_hydrogen_2025}. The model neglects this delay: a computed
			signal falls as soon as the flux falls, whereas the measured one may fall
			later.
	\end{remark}
	
	\begin{remark}[Local equilibrium]\label{rem:oriani}
		If hydrogen is trapped fast compared with its diffusion across the sheet,
		that is, if $k_t L_{\mathrm s}^2/D_L\gg1$, trapping and release balance at
		every point, $c_T = K c_L$, and~\eqref{eq:model_cl}--\eqref{eq:model_ct}
		reduce to
		\begin{equation}
			\partial_t c_L - \nabla\cdot(\Deff\nabla c_L) = 0,
			\qquad \Deff := \frac{D_L}{1+K},
			\label{eq:deff}
		\end{equation}
		the model of~\cite{oriani_diffusion_1970}; the derivation is given in the
		Supplementary Material, Section~S1.3. The exit coefficient
		$\kout$ also contains $D_L$, but in the sink regime of Remark~\ref{rem:biot}
		it only scales $m$. Since $m$ is compared with the data up to the scale
		$\alpha_j$, the parameters $D_L$, $K$ and $k_t$ then enter only through
		$\Deff$. The condition fails in a corner of the parameter box of the
		surrogate, where $D_L$ is large and $k_t$ is small
		(Section~\ref{sec:identifiability} and Supplementary Material,
		Section~S5). Finally, the trapping term
		in~\eqref{eq:model_ct} is linear, that is, the traps are assumed to be
		dilute; a saturation factor would make $\Deff$ depend on the
		concentration and would break the proportionality of
		Remark~\ref{rem:amplitude}.
	\end{remark}

	\section{Discontinuous Galerkin discretization}
	\label{sec:dg}
	
	This section briefly describes the discretization of~\eqref{eq:model}. Let
	$\mathcal{T}_h$ be a hexahedral mesh of $\Omega$ fitted to the interface
	$\Gamma$ and to the boundary partition, graded across the thickness of the
	sheet and of the coating. We denote by $\mathcal{F}_h^{i}$ the set of interior
	faces, by $n_F$ a fixed unit normal to $F\in\mathcal{F}_h^{i}$ pointing from
	the cell $T^-$ to the cell $T^+$, and we set $\jump{v}_F := v|_{T^-} -
	v|_{T^+}$. The discrete space $V_h$ is the space of piecewise polynomials of
	degree at most one in each variable on each cell, discontinuous across the faces; $c_L$ and $c_T$ are both
	approximated in $V_h$.
	
	In the spirit of~\cite[Section~4.5]{di_pietro_mathematical_2012}, the
	diffusion operator is discretized by the SWIP bilinear form
	\begin{equation}
		\begin{aligned}
			a_h(u,v) :={}& \sum_{T\in\mathcal{T}_h}\int_T D\nabla u\cdot\nabla v
			- \sum_{F\in\mathcal{F}_h^{i}}\int_F \Big(\wavg{D\nabla u}\cdot n_F\jump{v}_F
			+ \wavg{D\nabla v}\cdot n_F\jump{u}_F\Big) \\
			&+ \sum_{F\in\mathcal{F}_h^{i}}\int_F \eta\,\frac{\gamma_F}{h_F}\,
			\jump{u}_F\jump{v}_F
			+ \int_{\Gamma_{\mathrm B}} \kout\, u\, v,
		\end{aligned}
		\label{eq:swip}
	\end{equation}
	with the diffusion-dependent average and the harmonic-mean penalty coefficient
	\begin{equation}
		\wavg{a} := \frac{D^+}{D^-+D^+}\,a|_{T^-} + \frac{D^-}{D^-+D^+}\,a|_{T^+},
		\qquad \gamma_F := \frac{2D^-D^+}{D^-+D^+},
		\label{eq:weights}
	\end{equation}
	where $D^\pm := D|_{T^\pm}$ and $h_F$ is the average over $T^\pm$ of the
	smallest edge length. The jump conditions~\eqref{eq:model_jump} are enforced
	weakly by~\eqref{eq:swip}, and the Neumann
	conditions~\eqref{eq:model_entry} and~\eqref{eq:model_neumann} are natural.
	Across $\Gamma$, the ratio $\DZn/D_L$ ranges from about $10^{\valZnSteelRatioMinExp}$ to $10^{-3}$ %
	in our computations, and the weights~\eqref{eq:weights} make the penalty scale
	with the smaller diffusivity, consistently with~\cite{ern_discontinuous_2008}.
	Hereafter, we use $\eta := 100$, well above the coercivity threshold, of the %
	order of ten for this mesh (Supplementary Material, Section~S2). The
	trapping terms in~\eqref{eq:model_cl}--\eqref{eq:model_ct} are
	discretized cellwise.
	
	Time is discretized by the two-stage Radau~IIA method, an implicit
	Runge--Kutta method that damps the fast trapping reaction. The time step is $\Delta t := 1\unit{h}$, or $0.5\unit{h}$ for the %
	step responses of Section~\ref{sec:step}. The hydrogen content~\eqref{eq:qoi} is recorded
	every hour, which gives $101$ samples over $J$. At each step, the two stages of %
	$c_L$ and $c_T$ are solved together by a preconditioned iterative method with a
	relative tolerance of $10^{-7}$; on the three types where hydrogen crosses the zinc, a tolerance of $10^{-9}$ changes %
	$m$ by less than $0.001\,\%$ of its peak. The meshes comprise $38\,016$, $19\,008$, %
	$43\,200$, $60\,480$ and $32\,832$ cells for the five specimen types, with $12$ %
	graded layers across the sheet and $12$ across the coating. This corresponds
	to $\valUnknownsMinMillions\times10^{6}$ to $\valUnknownsMaxMillions\times10^{6}$ unknowns per step. The
	implementation relies on DOLFINx~\cite{baratta_dolfinx_2023}.
	
	The solver holds the entry flux at its value at the beginning of each time
	step (Section~\ref{sec:step}), which limits the order of convergence in time
	to one. The time discretization error at $\Delta t = 1\unit{h}$ is about %
	$\valTimeErrorRichardson\,\%$ of the peak value, and refining the mesh once changes $m$
	by $\valMeshChange\,\%$; both are much smaller than the scatter between replicates
	(Supplementary Material, Section~S2).

	\section{Calibration}
	\label{sec:calibration}
	
\begin{figure}[t]
		\centering
		\includegraphics[width=\textwidth]{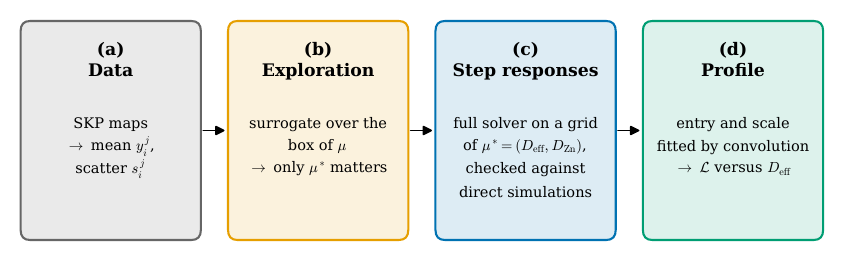}
		\caption{Calibration procedure. (a) The SKP maps give the mean hydrogen
			amounts and their scatter~\eqref{eq:data}. (b) A sparse-grid surrogate
			explores the box of the bulk parameters $\mu$ and locates the region where
			the model fits; its simulations show that the curves depend only on
			$\mu^*$~\eqref{eq:mustar}. (c) The full solver computes the step response of
			each specimen type on a grid of $\mu^*$; the procedure is checked against
			direct simulations. (d) For each value of $\Deff$, the entry law and the
			scale of each specimen type are fitted by convolution~\eqref{eq:duhamel},
			which gives the profile of the log-likelihood~\eqref{eq:loglik}. In (b)
			and (d), parameter values are ranked by this log-likelihood, built from
			the misfits~\eqref{eq:sigma} of the five specimen types. }
		\label{fig:workflow}
	\end{figure}

	In this section, we describe how the model is compared with the data presented in
	Section~\ref{sec:experiment}. We first define the misfit between a simulated
	curve and the measurements, and the likelihood built from it, which measures how
	probable the measurements are for given values of the parameters
	(Section~\ref{sec:misfit}). We then introduce a lower bound on the scatter
	between replicates (Section~\ref{sec:floor}). The calibration then
	proceeds in three steps; see Figure~\ref{fig:workflow}. First, a surrogate
	explores the box of the bulk parameters $\mu$ and locates the region where
	the model fits the data (Section~\ref{sec:explore}). Second, the full solver
	computes the step responses of Remark~\ref{rem:step} on a grid of $\mu^*$
	around this region (Section~\ref{sec:step}), and we verify the convolution
	that uses them (Section~\ref{sec:step}). Third, for each value of $\Deff$ on the
	grid, the entry parameters and the scales are fitted by convolution, which
	gives the best log-likelihood attainable at this value
	(Section~\ref{sec:search}).
	
	\subsection{Observation operator and misfit}
	\label{sec:misfit}
	
	Let $m_j(t;\mu,\vartheta_j)$ denote the hydrogen content~\eqref{eq:qoi}
	for the specimen type $j$, the bulk parameters~\eqref{eq:mu} and the entry
	parameters~\eqref{eq:theta}. A map started at $t_i^j$, the mean starting time of the $i$-th maps of
	the specimens of type $j$; see~\eqref{eq:data}, is completed at
	$t_i^j+w_j$, so that the data point $y_i^j$ is compared with the average of
	the model over the scan,
	\begin{equation}
		\overline{m}_i^{\,j}(\mu,\vartheta_j) := \frac{1}{w_j}\int_{t_i^j}^{t_i^j+w_j}
		m_j(t;\mu,\vartheta_j)\dd t,
		\label{eq:window}
	\end{equation}
	evaluated by the composite trapezoidal rule on the piecewise linear interpolant
	of the hourly samples. The scale $\alpha_j$ of
	Remark~\ref{rem:amplitude} is not known, and we choose the value that fits
	the data best. Each point is weighted by the inverse of its variance
	$(s_i^j)^2$, defined in~\eqref{eq:data}, so that the most reproducible points
	count most. The best scale minimizes the weighted sum of squares
	$\sum_{i\in\{1:N_j\}} \big((\alpha\,\overline{m}_i^{\,j}-y_i^j)/s_i^j\big)^2$
	over $\alpha$. This sum is a quadratic function of $\alpha$ with a
	positive leading coefficient. Its minimum is therefore the point where its
	derivative vanishes, which gives
	\begin{equation}
		\alpha_j^\star(\mu,\vartheta_j) :=
		\frac{\sum_{i\in\{1:N_j\}} y_i^j\,\overline{m}_i^{\,j}/(s_i^j)^2}
		{\sum_{i\in\{1:N_j\}} (\overline{m}_i^{\,j})^2/(s_i^j)^2},
		\label{eq:alpha}
	\end{equation}
	The misfit of the specimen type $j$ is the root mean square of the
	weighted residuals at this scale,
	\begin{equation}
		\sigma_j(\mu,\vartheta_j) := \bigg(\frac{1}{N_j}\sum_{i\in\{1:N_j\}}
		\Big(\frac{\alpha_j^\star\,\overline{m}_i^{\,j}-y_i^j}{s_i^j}\Big)^{2}
		\bigg)^{1/2}.
		\label{eq:sigma}
	\end{equation}
	The misfit is expressed in units of the scatter of the experiment itself:
	$\sigma_j\approx1$ means that the model differs from the mean of the replicates
	by as much as the replicates differ from each other. The calibration maximizes
	the log-likelihood
	\begin{equation}
		\mathcal{L}(\mu,\vartheta_1,\dots,\vartheta_5) := -\frac12\sum_{j\in\{1:5\}}
		N_j\,\sigma_j(\mu,\vartheta_j)^2,
		\label{eq:loglik}
	\end{equation}
	where the bulk parameters $\mu$ are shared by the five specimen types and the
	entry parameters are not. A difference of $\mathcal{L}$ is a pure number; we call it a number of units. Each data point enters~\eqref{eq:loglik}
	through the misfit~\eqref{eq:sigma}, and the model curve enters only through
	its average~\eqref{eq:window} over the scan of that point. Time therefore
	needs no other treatment. The scales are fitted in~\eqref{eq:alpha}, and
	not averaged over their possible values. At given parameters,
	\eqref{eq:loglik} is thus the best fit that any choice of the scales can
	attain. Such a function is called a profile
	likelihood~\cite{raue_structural_2009}. We use it to compare parameter values
	and to bound them (Section~\ref{sec:search}), and not as a probability
	distribution of the parameters. Since the data start with the first map
	that shows hydrogen (Section~\ref{sec:experiment}), \eqref{eq:loglik} does
	not see the maps before it, which show none. A curve can therefore fit the
	data well and still predict hydrogen before it was detected. For this reason,
	we compare the predicted and the measured times of first detection
	separately, in Section~\ref{sec:entry}.
	
	\subsection{Lower bound on the replicate scatter}
	\label{sec:floor}
	
	With two or three replicates, the standard deviation $s_i^j$ is itself poorly
	estimated, and a small value gives a very large weight in~\eqref{eq:sigma}.
	For the intact coating, the five points with the smallest $s_i^j$, out of $23$, %
	carry $\valWeightTopFiveShareRaw\,\%$ of the total weight $\sum_i (s_i^j)^{-2}$, and the ratio
	between the largest and the smallest weight is $\valWeightRatioRaw$
	(Supplementary Material, Figure~S3.1). To limit this effect, we bound the relative scatter from
	below before any fitting and for all the specimen types,
	\begin{equation}
		s_i^{j,\star} := \max\big(s_i^j,\ \varrho\,|y_i^j|\big), \qquad
		\varrho := 0.27, %
		\label{eq:floor}
	\end{equation}
	and $s_i^{j,\star}$ replaces $s_i^j$ in~\eqref{eq:alpha}--\eqref{eq:sigma}.
	Here, $y_i^j$ and $s_i^j$ are the mean and the standard deviation over the
	specimens defined in~\eqref{eq:data}, both in mol. The two terms
	of~\eqref{eq:floor} thus have the same unit. The model curve
	$\overline{m}_i^{\,j}$ is brought to this unit by the scale $\alpha_j$. The
	value of $\varrho$ is the typical relative scatter between replicates: the
	median of $s_i^j/y_i^j$ over the record is $\valMedianScatterBare$, $\valMedianScatterLine$ and $\valMedianScatterSmallCircle$ for the
	bare steel, the line defect and the $0.5\unit{mm}$ defect, which are the three %
	specimen types with three replicates at most points. With~\eqref{eq:floor}, the share of the
	five heaviest points of the intact coating decreases to $\valWeightTopFiveShareFloor\,\%$ and the
	ratio between the extreme weights to $\valWeightRatioFloor$.

	\subsection{Exploration with a surrogate}
	\label{sec:explore}
	
	The bulk parameters are not known in advance: the box of the surrogate
	spans several decades for most of them (Supplementary Material,
	Table~S9.1). In this step, the entry starts at once, $t_0=0$,
	with a slow decay held fixed, which changes $\Phi$ by at most
	$\valDecayDeviation\,\%$ over the record. We build a sparse-grid surrogate
	of $m_j$ over the box, from $\valSurrogateSims$ simulations of the full
	solver (Supplementary Material, Section~S9). Evaluated in milliseconds, it locates the region where the
	model fits the data: the good fits that it finds, checked with the full
	solver, lie at $\Deff$ between $\valVerifiedDeffMin$ and $\valVerifiedDeffMax\unit{m^2\,s^{-1}}$, the best at
	$\Deff = 7.2\times10^{-12}$ and $\DZn = 2.4\times10^{-16}\unit{m^2\,s^{-1}}$. Its error %
	against the full solver at these fits is $\valSurrogateErrorMin$ to $\valSurrogateErrorMax\,\%$ of the peak value,
	comparable with the replicate scatter. The surrogate can therefore point to
	the region of the good fits, but not rank parameter values within it, and
	every misfit reported below is computed with the full solver.
	
	\subsection{Step responses}
	\label{sec:step}
	
	The surrogate explored only entries that start at once, with a rise time
	$\tau_a\le31.6\unit{h}$ (Table~S9.1). We now let the start time and the rise time %
	of each specimen type vary freely, on a grid of the reduced bulk parameters
	$\mu^*$~\eqref{eq:mustar}. At each point of the grid, one simulation gives the step
	response~\eqref{eq:step}, and the curve $m$ of every entry law follows from the
	convolution~\eqref{eq:duhamel} (Remark~\ref{rem:step}), which takes a fraction of a second. Since
	problem~\eqref{eq:model} is linear, this introduces no modelling approximation, only
	discretization errors, which we check below.
	
	For each specimen type, the step response is computed with the full solver
	on the grid
	\begin{equation}
		\begin{aligned}
			\Deff &\in \{5,\,7.2,\,10,\,15,\,30,\,60,\,130,\,300\}\times10^{-12}\unit{m^2\,s^{-1}}, \\ %
			\DZn &\in \{0.5,\,1,\,2.4,\,10,\,30,\,100\}\times10^{-16}\unit{m^2\,s^{-1}}. %
		\end{aligned}
		\label{eq:grid}
	\end{equation}
	The grid contains the best parameter set found with the surrogate
	(Section~\ref{sec:explore}). The values of $\Deff$ start just below the good
	fits of the surrogate, and extend beyond the effective diffusivity
	measured by permeation on the same steel,
	$1.3\times10^{-10}\unit{m^2\,s^{-1}}$~\cite{rudomilova_hydrogen_2025, %
		rudomilova_effect_2020}, up to $3\times10^{-10}\unit{m^2\,s^{-1}}$. The %
	values of $\DZn$ extend from about five times below the best value of the
	surrogate to forty times above it, and include the range of the value
	$1.5\times10^{-15}\unit{m^2\,s^{-1}}$ used %
	in~\cite{rudomilova_hydrogen_2025}, measured in~\cite{cao_diffusion_2002}
	on electroplated zinc. Since the curves depend
	on $(D_L,K,k_t)$ only through $\Deff$ (Remark~\ref{rem:oriani}), each point of the grid is
	realized with $K=1$, so that $D_L = 2\Deff$ by~\eqref{eq:deff}, and with
	$k_t = 1\unit{s^{-1}}$, fast enough for the local equilibrium of %
	Remark~\ref{rem:oriani}. For the bare steel and the $2\unit{mm}$ defect, the %
	entry region is exposed steel, and hydrogen enters the steel without crossing
	the coating, so that $\DZn$ has practically no effect; for these two types,
	only $\DZn = 2.4\times10^{-16}\unit{m^2\,s^{-1}}$ is computed. This gives $\valStepSims$ %
	simulations, for a cost of $\valStepCostTotalHundreds\times10^{2}$ core-hours;
	one step response takes between $\valStepCostMin$ and $\valStepCostMax$
	core-hours, $\valStepCostMean$ core-hours on average.
	
	The step response is computed with an entry that rises within a fraction
	of the time step, shifted back by one time step, and interpolated between
	its hourly values (Supplementary Material, Section~S4).
	The shift is a numerical correction: the solver evaluates the entry
	flux at the beginning of each time step, so that nothing enters during the
	first step.
	We verify this procedure on one example per specimen type, against a direct
	simulation with the entry law itself and a trapping ratio $K=\valRefTrapRatio$ instead
	of $1$, at the same $\Deff$. The two curves differ by $\valReconstructionMin$ to
	$\valReconstructionMax\,\%$ of their peak value, below the time discretization error
	(Supplementary Material, Section~S4).

	\subsection{Profile of the log-likelihood}
	\label{sec:search}
	
	For each value of $\Deff$
	in~\eqref{eq:grid}, we maximize~\eqref{eq:loglik} over all the other
	parameters. These are, for each specimen type, the start time
	$t_0\in\{0,1,\dots,40\}\unit{h}$%
	; its step, $1\unit{h}$, is shorter than one map, and its %
	largest value lies well after the latest first detection of the five
	types, at $17\unit{h}$ on the intact coating; %
	the rise time $\tau_a$ over $50$ values distributed on a logarithmic scale, %
	between $0.1\unit{h}$, an entry complete almost at once, and %
	$3000\unit{h}$, thirty times the duration of the record, an entry that keeps rising %
	throughout the measurement; and the scale~\eqref{eq:alpha}. The entry is
	taken without decay, $f_r=1$; Section~\ref{sec:decay} shows that the measurements do not require a decay. For all
	the specimen types together, $\DZn$ is chosen among the values of~\eqref{eq:grid}.
	The diffusivity of the coating is a single value, since the coating is the
	same on every specimen; it affects only the three specimen types where hydrogen
	crosses the coating. A coarse grid suffices, since $\DZn$ is determined
	only roughly: on the intact coating, a smaller $\DZn$ can be compensated by
	an earlier start of the entry (Section~\ref{sec:equations}). Section~\ref{sec:entry}
	shows that the data exclude the lowest value of the grid but not the highest,
	so that the grid bounds $\DZn$ from below only. Each entry law is evaluated by the
	convolution~\eqref{eq:duhamel} of the step response. The result is the best
	log-likelihood that the model can attain at each value of $\Deff$, called
	the profile of the log-likelihood.
	
	The profile depends on which entry laws are allowed in the maximization. To
	see how far the conclusions rest on this choice, we compute it under two assumptions on the entry~\eqref{eq:entry_flux}:
	\begin{itemize}
		\item entry at once: $t_0=0$ for every specimen type. Hydrogen enters
		as soon as the humidity is raised, which is the usual assumption;
		\item delayed entry: $t_0\in\{0,1,\dots,40\}\unit{h}$. The corrosion of %
		the entry side may need some hours before it produces hydrogen
		(Section~\ref{sec:equations}), and this time may differ between the
		specimen types, whose entry sides differ.
	\end{itemize}
	Under both assumptions, the rise time of each specimen type is free in
	the same range, $\tau_a\in[0.1,\,3000]\unit{h}$. Its smallest value describes %
	an entry that reaches its full strength almost at once; its largest, an
	entry that keeps rising over the whole record as the corrosion of the
	deposit proceeds. The delayed entry contains the entry at once as the case
	$t_0=0$. The profile with a delayed entry is therefore the best
	log-likelihood attainable at each value of $\Deff$ over all the start and
	rise times considered. The profile with an entry at once shows which
	conclusions rest on a late start of the entry. Under both
	assumptions, the magnitude of the entry is not part of the search: it is
	contained in the scale $\alpha_j$ of each specimen type
	(Remark~\ref{rem:amplitude}), which is fitted by~\eqref{eq:alpha}.
	
	In~\eqref{eq:sigma}, each point is weighted by the scatter between
	specimens, $1/(s_i^j)^2$, and not by the uncertainty of the mean of the
	$n_i^j$ specimens, which is $\sqrt{n_i^j}$ times smaller: a misfit of one
	then means that the model lies as close to the mean as the specimens lie to
	each other. $\mathcal{L}$ is thus a log-likelihood weighted by the scatter,
	defined up to a constant. With the weights $n_i^j/(s_i^j)^2$, every
	exclusion reported below is stronger; with a delayed entry, for instance,
	the lower bound on $\Deff$ rises to between $\valSeCrossCLo$ and
	$\valSeCrossCHi\unit{m^2\,s^{-1}}$. The bounds that we give are thus
	conservative. To bound a single parameter, we use the usual
	rule~\cite{raue_structural_2009}: the values within $1.92$ units of the maximum form a $95\,\%$ %
	confidence interval, as for a Gaussian, whose log-likelihood falls by
	$1.96^2/2 = 1.92$ units at $1.96$ standard deviations from the centre. With two %
	or three replicates per point and residuals correlated in time, this level is
	only approximate, and we use the threshold as a guide.
	Two assumptions on the entry that differ by $k$ parameters, the simpler one
	being a special case of the other, are compared by the same
	rule~\cite{raue_structural_2009}: the larger model is needed only if it raises
	$\mathcal{L}$ by more than half the $95\,\%$ quantile of the $\chi^2$ %
	distribution with $k$ degrees of freedom, that is, $\valThresholdTwo$ units for two
	parameters, $\valLogLikThresholdFive$ for five and $\valDecayThreshold$ for ten. When the simpler
	assumption lies at the edge of the range of the added parameters, as an entry
	at once, $t_0=0$, at the edge of $t_0\ge0$, the ratio of the likelihoods follows
	a mixture of $\chi^2$ distributions~\cite{self_asymptotic_1987}, and the
	threshold is lower: $\valThresholdOneEdge$ units for one such parameter and $\valLogLikThresholdFiveEdge$ for five. For the
	decay of Section~\ref{sec:decay}, five of the ten added parameters lie at the edge, and the
	threshold is at least $\valDecayThresholdEdge$ units.
	The same rule bounds two parameters together, such as the start and the rise
	times of one type: the pairs within $\valThresholdTwo$ units of the maximum are compatible with the measurements.
	The misfits of the fits reported below lie well below one, since the mean of
	two or three specimens varies less than the specimens themselves, and the
	scatter is bounded from below. Being within the
	scatter is therefore a weak test, which several assumptions pass; the
	assumptions are compared through the differences of $\mathcal{L}$.
	Finally, an error of the size of the time discretization error changes
	$\mathcal{L}$ by at most $\valNoiseWorstTypeMax$ units per type and $\valNoiseWorstSum$ units for the five types
	together, so that smaller differences are not resolved.

	\section{\texorpdfstring{Results and discussion}{Results and discussion}}
	\label{sec:results}
	
	In this section, we first check which bulk parameters the measurements determine
	(Section~\ref{sec:identifiability}), and whether the entry needs a decay
	(Section~\ref{sec:decay}). Then, we bound the effective diffusivity
	of the steel (Section~\ref{sec:profile}). Finally, we set it to the value measured by permeation on
	the same steel. We show that the model then reproduces the five specimen
	types within the scatter between replicates, and we discuss when hydrogen
	enters each of them (Section~\ref{sec:entry}, and Section~\ref{sec:intact}
		for the intact coating). We close with the significance of the model,
		its limitations and its future use (Section~\ref{sec:outlook}).
	
	\subsection{Identifiability of the bulk parameters}
	\label{sec:identifiability}
	
	We first check, with full-solver simulations, that the curve $m$ depends on
	$D_L$, $K$ and $k_t$ only through the effective diffusivity
	$\Deff$~\eqref{eq:deff}, as predicted by Remark~\ref{rem:oriani}. We compare
	pairs of simulations with the same $\Deff$ and different $D_L$, $K$ or
	$k_t$: the second curve is rescaled onto the first by~\eqref{eq:alpha}, and
	we take their largest difference over $J$, relative to the peak value
	(Supplementary Material, Section~S5). For the bare
	steel and the $2\unit{mm}$ defect, $\valPairsBare$ and $\valPairsLargeCircle$ %
	pairs of simulations of the surrogate differ in $D_L$ by up to a factor of
	$\valPairsFactor$, with $K$ up to $\valPairsKMax$; their curves differ by
	$\valPairsDiffMin$ to $\valPairsDiffMax\,\%$ of their peak value. For the
	intact coating, two step responses with the same $\Deff$ and $\DZn$ and a
	lattice diffusivity thirty times larger differ by $\valTestA\,\%$. Pairs
	that differ only in the trapping rate differ by at most
	$\valKtPairsDiffMax\,\%$. All these differences lie far below the replicate
	scatter, of about $27\,\%$ (Section~\ref{sec:floor}). The measurements %
	therefore determine $\Deff$, but not $D_L$, $K$ and $k_t$ separately, and
	$\Deff$ and $\DZn$ are the only bulk parameters that we report.
	
	\subsection{Decay of the entry}
	\label{sec:decay}
	
	Section~\ref{sec:search} takes the entry~\eqref{eq:entry_flux} without decay,
	$f_r=1$. Refitting every step response of the grid~\eqref{eq:grid} with a
	decay on each specimen type, $\tau_d$ from $31.6$ to $3162\unit{h}$ and %
	$f_r$ from $0$ to $1$, raises the log-likelihood of the five types together
	by at most $\valDecayGainMax$ units, and by $\valDecayGainPerm$ units at the
	permeation value, whereas ten added parameters would require at least
	$\valDecayThresholdEdge$ units (Section~\ref{sec:search}). The measurements
	thus do not require a decay. They exclude only decays in which at least
	$\valDecayExclLossMin\,\%$ of the flux fades within
	$\valDecayExclTauMax\unit{h}$, and only on some types (Supplementary
	Material, Section~S6). The decline of the signal reported on the
	$2\unit{mm}$ defect in~\cite{rudomilova_hydrogen_2025}, %
	$\valLargeCircleDropPct\,\%$ of the mean amount between
	$\valLargeCirclePeakHours$ and $\valLargeCircleLastHours\unit{h}$ in our
	data, lies within the scatter between its specimens, and the total of the
	raw maps declines more (Remark~\ref{rem:bands}). The lower bound on $\Deff$
	does not rest on this late record (Section~\ref{sec:profile}).

	\subsection{Effective diffusivity and entry law}
	\label{sec:profile}
	
	This section determines the effective diffusivity of the steel, $\Deff$.
	The diffusivity of the coating, which takes only six values on the
	grid~\eqref{eq:grid}, is refitted here at each value of $\Deff$, and is
	discussed with the entry parameters of each type in
	Section~\ref{sec:entry}.
	
\begin{figure}[t]
		\centering
		\includegraphics[width=\textwidth]{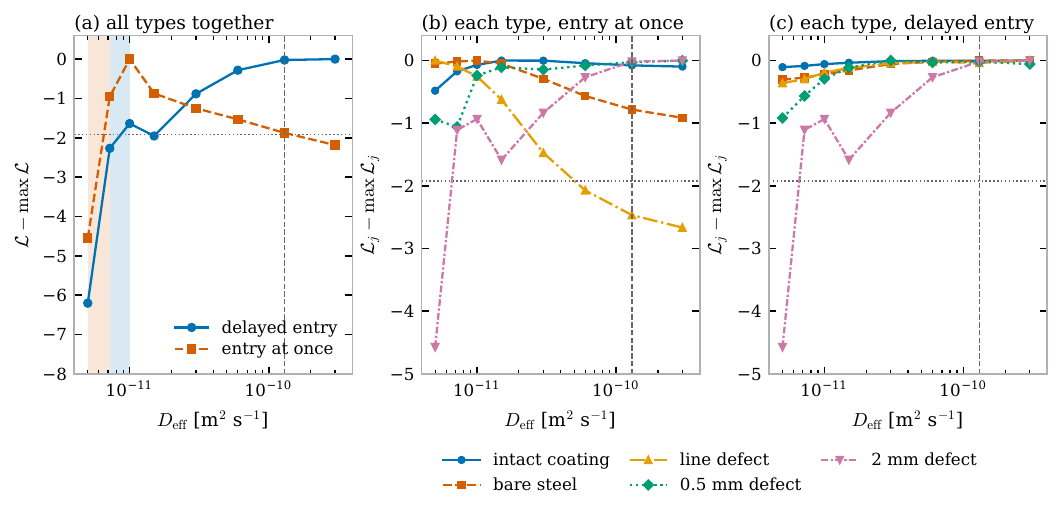}
		\caption{(a) Log-likelihood~\eqref{eq:loglik}, relative to its maximum, as a
			function of the effective diffusivity, for the five specimen types
			together, with an entry that starts at once and with a delayed entry
			(Section~\ref{sec:search}). (b), (c) Contribution of each specimen type
			to~\eqref{eq:loglik}, relative to its own maximum, under each assumption.
			At each value of $\Deff$, the diffusivity of the coating, the entry
			parameters and the scale of each specimen type are refitted; in (b) and
			(c), $\DZn$ is that of the five types together. Dotted line: decrease by $1.92$ units from the maximum of each curve. Shaded in (a): interval that contains the lower bound, for each assumption. Dashed line: permeation %
			value of the same steel~\cite{rudomilova_hydrogen_2025}. Full solver,
			step responses on the grid~\eqref{eq:grid}.}
		\label{fig:profile}
	\end{figure}

	Figure~\ref{fig:profile}(a) shows the profile of the log-likelihood,
	that is, the best log-likelihood~\eqref{eq:loglik} attainable at each value
	of $\Deff$ on the grid~\eqref{eq:grid}, from $5\times10^{-12}$ to %
	$3\times10^{-10}\unit{m^2\,s^{-1}}$, with an entry that starts at once and %
	with a delayed entry (Section~\ref{sec:search}). The log-likelihood is the
	sum of the contributions of the five specimen types, which share $\Deff$
	and $\DZn$. At each value of $\Deff$, it is the best fit that the model can
	reach over all the other parameters, so that a value excluded by the profile
	fits the measurements for no choice of them. Each profile is drawn relative to
	its own maximum, $\mathcal{L}-\max\mathcal{L}$, since $\mathcal{L}$ is defined up to a constant. A value of
	$\Deff$ is then compatible with the measurements if its profile lies above the
	dotted line, $1.92$ units below zero (Section~\ref{sec:search}). %
	
	The two profiles have their maxima at different values of $\Deff$:
	\begin{itemize}
		\item with a delayed entry, the profile increases with $\Deff$, apart
		from a dip of $\valProfCDip$ units at $1.5\times10^{-11}\unit{m^2\,s^{-1}}$, where it touches the %
		dotted line ($\valProfCDipDepth$ units below the maximum; within the numerical noise of
		$\mathcal{L}$, it may lie on either side of the threshold, and we do not count
		it as excluded), and is nearly flat above $6\times10^{-11}\unit{m^2\,s^{-1}}$. Its %
		maximum is at the largest value of the grid. The effective diffusivity
		measured by permeation on the same steel,
		$1.3\times10^{-10}\unit{m^2\,s^{-1}}$ (Section~\ref{sec:step}), lies only %
		$\valProfCPerm$ units below it, a difference within the numerical noise. Apparent diffusivities between $0.8$ and %
		$1.6\times10^{-10}\unit{m^2\,s^{-1}}$ are also measured in~\cite{mallick_study_2021} on a %
		DP1000 sheet from another supplier, at $35\unit{^\circ C}$; %
		\item with an entry at once, the profile has its maximum at $\Deff =
		\valDeffMaxLawB\unit{m^2\,s^{-1}}$ and then decreases slowly. It stays above the dotted
		line up to $\Deff = \valDeffUpperLawB\unit{m^2\,s^{-1}}$. The permeation value lies
		$\valProfBPerm$ units below the maximum, at the threshold within the
		numerical noise.
	\end{itemize}
	Towards small values of $\Deff$, both profiles fall steeply. The smallest value of
	the grid, $\Deff = 5\times10^{-12}\unit{m^2\,s^{-1}}$, lies $\valProfLowestC$ units below the %
	maximum of its profile with a delayed entry, and $\valProfLowestB$ units with an entry
	at once. Coming from small values, each profile rises above the dotted
	line. With an entry at once, it crosses between $\valDeffCrossBLo$ and
	$\valDeffCrossBHi\unit{m^2\,s^{-1}}$. With a delayed entry, it crosses between $\valDeffCrossCLo$ and
	$\valDeffCrossCHi\unit{m^2\,s^{-1}}$, since $\Deff = \valDeffCrossCLo\unit{m^2\,s^{-1}}$ still lies $\valProfCSecond$ units below
	the maximum. These intervals are shaded in Figure~\ref{fig:profile}(a). The
	crossing is the lower bound on $\Deff$: smaller values lie beyond the
	threshold for every entry law of the assumption considered. The bound
	holds under four changes to the analysis, with a delayed entry
	(Supplementary Material, Section~S8): a decay of the entry
	(Section~\ref{sec:decay}), a lower bound $\varrho$ of the scatter of
	$0.20$ or $0.35$ instead of $0.27$, the record of the $2\unit{mm}$ defect %
	cut at $50\unit{h}$, where the measured amounts and the total of the raw %
	maps part (Remark~\ref{rem:bands}), and the total of the raw maps in place
	of the measured amounts. In every case, $\Deff = 5\times10^{-12}\unit{m^2\,s^{-1}}$ %
	stays beyond the threshold. Finally, the bound rests on an entry
	imposed as a flux (Section~\ref{sec:equations}): a fixed concentration below the
	entry face would let hydrogen cross the sheet sooner for a given $\Deff$, and
	would thus lower the bound.
	
	The five specimen types do not constrain $\Deff$ in the same way.
	Figure~\ref{fig:profile}(b) and~(c) show the contribution of each type,
	relative to its own maximum, under each assumption.
	
	The lower bound comes mainly from the $2\unit{mm}$ defect, and to a lesser %
	extent from the $0.5\unit{mm}$ defect. %
	On these two types, hydrogen is detected early: the first
	map that shows hydrogen covers $t\in[\valDetectMeasFromLargeCircle,\,\valDetectMeasToLargeCircle]\unit{h}$ on the $2\unit{mm}$ defect and %
	$t\in[\valDetectMeasFromSmallCircle,\,\valDetectMeasToSmallCircle]\unit{h}$ on the $0.5\unit{mm}$ defect. %
	In a steel with a small effective diffusivity, which we call a slow steel,
	hydrogen needs longer to diffuse through the sheet than the time to these
	maps, and the computed signal appears after them. A later
	start of the entry cannot compensate, since it only adds to this delay.
	The fitted entry of these two types therefore starts at once, $t_0=0$, at
	every value of $\Deff$, even when a delayed entry is allowed; only on the
	$0.5\unit{mm}$ defect at the largest value, where the fitted zinc is fast, %
	does it start later, after $\valSmallCircleStartTopDeff\unit{h}$. At $\Deff =
	5\times10^{-12}\unit{m^2\,s^{-1}}$, the $2\unit{mm}$ defect alone lies %
	$\valTypeLargeCircleLowest$ units below its own maximum over $\Deff$ under both
	assumptions, beyond the threshold. For the five types together, measured from their joint maximum
	rather than from the maximum of each type, the drop at this value is
	$\valProfLowestB$ units with an entry at once and $\valProfLowestC$ units
	with a delayed entry, and the two circular defects account for
	$\valProfLowestCircB$ and $\valProfLowestCircC$ units of it. The lower bound on $\Deff$ thus comes from the
	two types whose entry starts at once under both assumptions, and it does
	not rest on the assumed start of the entry.
	
	With an entry at once, the decrease above the maximum comes mainly from the
	line defect, and to a lesser extent from the bare steel, see Figure~\ref{fig:profile}(b). On these two types,
	the first signal appears only after $6$ to $7\unit{h}$. With an entry that %
	starts at once, a steel with a high effective diffusivity, which we call a fast steel, brings hydrogen to the exit face too early: at
	the permeation value, the line defect lies $\valTypeLinePermB$ units below its own maximum over $\Deff$, and
	the bare steel $\valTypeBarePermB$ units. With a delayed entry, their entry starts later,
	and the permeation value lies at most $\valTypeBareLinePermCMax$ units below their maxima. On
	these two types, a slow steel with an entry that starts at once and a fast
	steel with an entry that starts late thus fit equally well. The intact
	coating lies within $\valTypeIntactMaxDropBC$ units of its maximum at every value of $\Deff$,
	under both assumptions, and constrains $\Deff$ little.
	
	The measurements thus bound the effective diffusivity from below,
	$\Deff > \valDeffLowerBound\unit{m^2\,s^{-1}}$, under both assumptions. Since the
	grid~\eqref{eq:grid} is coarse, the lower bound itself is known only to lie
	in $[\valDeffLowerBound,\,\valDeffLowerBoundNext]\unit{m^2\,s^{-1}}$ with an entry at once, and in
	$[\valDeffCrossCLo,\,\valDeffCrossCHi]\unit{m^2\,s^{-1}}$ with a delayed entry. From above, they bound $\Deff$
	only if the entry is assumed to start at once, and then only weakly: the
	permeation value lies at the threshold. With a delayed entry, they
	do not bound $\Deff$ from above.
	
	In practice, the time at which hydrogen appears on the exit face is
	roughly the sum of two delays: the time before the entry starts, and the time that
	hydrogen needs to diffuse through the sheet. The measurements fix this sum,
	and not its two parts. Where the entry starts at once, as on the circular
	defects, the sum reduces to the diffusion delay, and this is what bounds
	$\Deff$ from below: a slower steel would bring hydrogen to the exit face of
	these defects later than it was detected. No specimen type plays the same
	role from above, since the short diffusion delay of a fast steel can always
	be completed by a later start of the entry. The effective diffusivity of
	the steel must therefore come from an independent measurement, such as the
	permeation test on the same steel.
	
	\subsection{Entry at the permeation value of the steel}
	\label{sec:entry}
	
\begin{figure}[!tp]
		\centering
		\includegraphics[width=\textwidth]{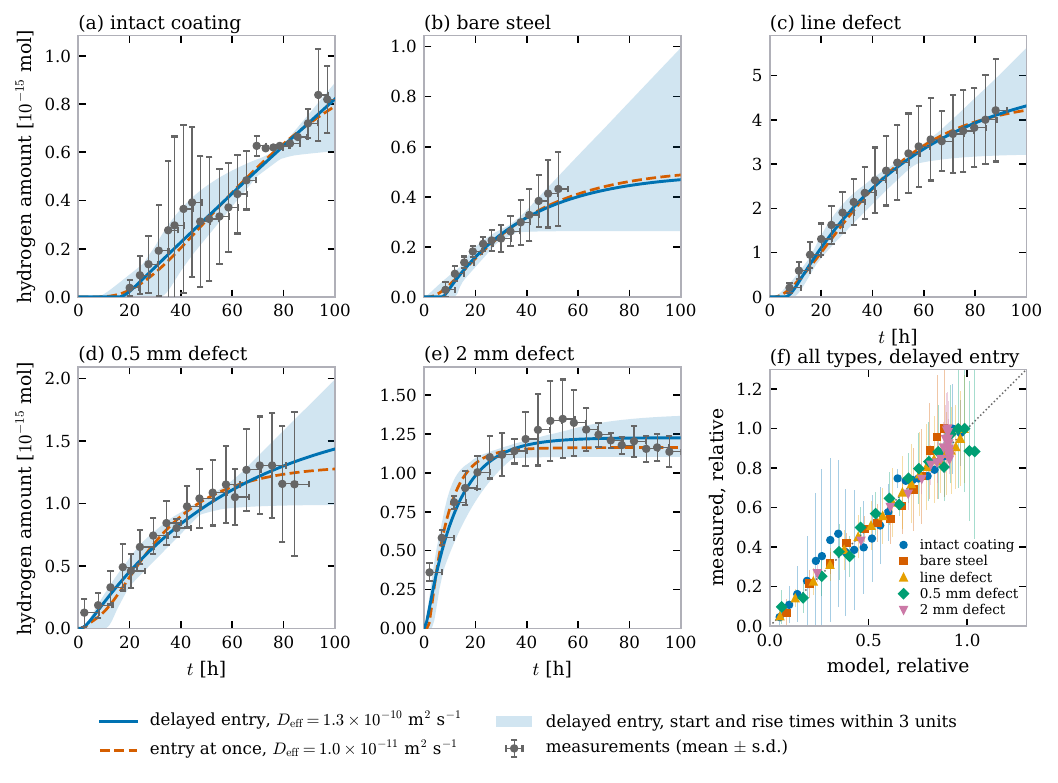}
		\caption{Hydrogen amount on the exit face for the five specimen types.
			Bullets: mean over the specimens with the standard deviation as delivered
			(vertical bars) and the duration of the scan (horizontal bars, from the
			starting time of the map). Solid line: full model at the permeation value
			$\Deff = 1.3\times10^{-10}\unit{m^2\,s^{-1}}$ with a delayed entry, %
			$\DZn = \valDZnBestPerm\unit{m^2\,s^{-1}}$. Dashed line: full model at the maximum
			with an entry that starts at once, $\Deff = \valDeffMaxLawB$ and $\DZn =
			\valDZnMaxLawB\unit{m^2\,s^{-1}}$. The
			scale and the entry are fitted for each panel. Shaded: curves of the
			specimen type whose log-likelihood lies within $\valThresholdTwo$ units of its %
			maximum, at the same $\Deff$ and $\DZn$ as the solid line, the start and
			rise times varying. (f) Measured means of (a)--(e) (vertical axis)
				against the full model at the permeation value, the solid blue lines of
				(a)--(e), at the same times (horizontal axis), both divided by the
				largest measured mean of the type; bars: standard deviation as
				delivered; dotted line: perfect agreement.}
		\label{fig:fit}
	\end{figure}

	We now set $\Deff$ to the permeation value $1.3\times10^{-10}\unit{m^2\,s^{-1}}$ %
	and look at the entry that the measurements then require, with a delayed
	entry. The value of $\DZn$ on the grid~\eqref{eq:grid} that maximizes the
	log-likelihood at this $\Deff$ is $\DZn = \valDZnBestPerm\unit{m^2\,s^{-1}}$. For each
	specimen type, the start time $t_0$, the rise time $\tau_a$ and the scale
	$\alpha_j$ are those that maximize~\eqref{eq:loglik}, as described in
	Section~\ref{sec:search}. Figure~\ref{fig:fit} compares the measurements with
	the full-model curves at this point. Table~\ref{tab:entry} collects the start
	and rise times and the misfits.
	
	The model reproduces the five specimen types within the scatter between
	replicates: the misfits~\eqref{eq:sigma} are $\sigma_j\in[\valMisfitPermMin,\,\valMisfitPermMax]$. A misfit
	below one means that the model lies, on average, closer to the mean of the
	replicates than the replicates lie to each other (Section~\ref{sec:misfit}).
	Figure~\ref{fig:fit}(f) shows the same agreement in a single plot.
		Each of the $\valParityPoints$ data points of the five types is plotted
		with the measured mean on the vertical axis and the model at the same time
		on the horizontal axis, both divided by the largest measured mean of the
		type, so that all types share one scale. A model that matched every mean
		would put all the points on the diagonal. The points lie close to it: the
		coefficient of determination about the diagonal is $\valParityRsq$, and the model lies within
		one standard deviation of the two or three replicates at
		$\valParityWithinN$ of the $\valParityPoints$ points. These points are
		fitted, not predicted.
	The shaded band in Figure~\ref{fig:fit} shows how far the curve of
	each type can move. At the same $\Deff$ and $\DZn$, the start and the rise
	times are varied, and the band collects the curves whose log-likelihood
	for this type lies within $\valThresholdTwo$ units of its maximum, the threshold for %
	two parameters (Section~\ref{sec:search}). It is narrow where %
	the measurements are dense, and widens after the last map, as on the bare
	steel. The entry starts at once on the two circular defects, with a start of a few hours not excluded on the $0.5\unit{mm}$ defect, and some hours later on the line defect; on bare steel, a late start and a slow rise fit equally well, and on the intact coating, the start time %
	depends on the diffusivity of the zinc (see below); see Table~\ref{tab:entry}.
	
	The predicted times of first detection are consistent with the measurements.
	We call predicted first detection the starting time of the first map whose
	average~\eqref{eq:window} reaches the hydrogen amount measured at first
	detection, averaged over the specimens of the type, and we compare it with
	the first map that showed hydrogen on the earliest specimen
	(Section~\ref{sec:experiment}). The comparison is only indicative, since the
	prediction uses an average over the specimens, and it is not independent of
	the fit: on the bare steel, the line defect and the $2\unit{mm}$ defect, the %
	amount at first detection is that of the first data point. For the five
	types, the predicted time lies within the first map that showed hydrogen,
	near its end for the $0.5\unit{mm}$ defect. %
	
	\begin{table}[t]
		\centering
		\caption{Fitted entry at the permeation value $\Deff =
			1.3\times10^{-10}\unit{m^2\,s^{-1}}$ with a delayed entry, $\DZn = %
			\valDZnBestPerm\unit{m^2\,s^{-1}}$: start time $t_0$ (best value, and range
			over which the log-likelihood of the specimen type stays within $1.92$ units %
			of its maximum, the rise time being refitted), rise time $\tau_a$, and misfit
			$\sigma$. Last column: misfit at the maximum with an entry that starts at
			once, $\Deff = \valDeffMaxLawB$ and $\DZn = \valDZnMaxLawB\unit{m^2\,s^{-1}}$ (Remark~\ref{rem:at_once}).}
		\label{tab:entry}
		\begin{tabular}{lcccc}
			\toprule
			Specimen type & $t_0$ [h] & $\tau_a$ [h] & $\sigma$, delayed & $\sigma$, at once\\
			\midrule
			Intact coating        & \textval{\valStartIntact} (\textval{\valStartLoIntact}--\textval{\valStartHiIntact}) & \textval{\valRiseIntact}  & \textval{\valSigmaCIntact} & \textval{\valSigmaBIntact}\\
			Bare steel            & \textval{\valStartBare} (\textval{\valStartLoBare}--\textval{\valStartHiBare})  & \textval{\valRiseBare} & \textval{\valSigmaCBare} & \textval{\valSigmaBBare}\\
			Line defect           & \textval{\valStartLine} (\textval{\valStartLoLine}--\textval{\valStartHiLine})   & \textval{\valRiseLine}   & \textval{\valSigmaCLine} & \textval{\valSigmaBLine}\\
			$0.5\unit{mm}$ defect & \textval{\valStartSmallCircle} (\textval{\valStartLoSmallCircle}--\textval{\valStartHiSmallCircle})   & \textval{\valRiseSmallCircle} & \textval{\valSigmaCSmallCircle} & \textval{\valSigmaBSmallCircle}\\ %
			$2\unit{mm}$ defect   & \textval{\valStartLargeCircle} (\textval{\valStartLoLargeCircle}--\textval{\valStartHiLargeCircle})   & \textval{\valRiseLargeCircle} & \textval{\valSigmaCLargeCircle} & \textval{\valSigmaBLargeCircle}\\ %
			\bottomrule
		\end{tabular}
	\end{table}
	
	\begin{figure}[t]
		\centering
		\includegraphics[width=\textwidth]{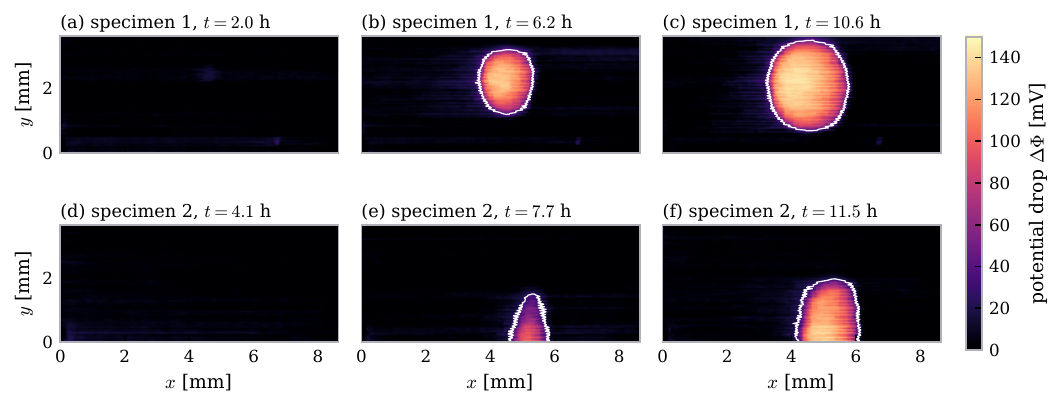}
		\caption{Potential drop on the exit face of two specimens with a line
			defect, with respect to the maps recorded before the humidity was raised:
			map before the first map with hydrogen (a), (d), first map with hydrogen
			(b), (e), and next map (c), (f); $t$ is the starting time of the map. White
			line: lowest band limit of the processing of~\cite{rudomilova_hydrogen_2025}
			for this specimen, $\valOnsetCutFirst$ and $\valOnsetCutSecond\unit{mV}$, drawn on this drop field for orientation. The area of low potential, where hydrogen leaves the exit face, appears between two maps.}
		\label{fig:onset}
	\end{figure}
	
	On the two circular defects, the entry starts at once: the best start time is $t_0=0$, and the range is $t_0\le\valStartHiLargeCircle\unit{h}$ for the $2\unit{mm}$ defect and $t_0\le\valStartHiSmallCircle\unit{h}$ for the %
	$0.5\unit{mm}$ defect, where a later start, within a few map durations, is thus not excluded. On the line defect, it starts after about $\valStartLine\unit{h}$, %
	$t_0\in[\valStartLoLine,\,\valStartHiLine]\unit{h}$, and a start at once is excluded: it lies
	$\valStartZeroBelowLine$ units below the fit with the best start time at the same $\Deff$, beyond the threshold of
	$\valThresholdOneEdge$ units for a parameter at the edge of its range and the
	numerical noise of one type (Section~\ref{sec:search}). On the bare steel, the best start time is
	$\valStartBare\unit{h}$, but an entry that starts at once and rises slowly fits almost as
	well, so that $t_0\in[\valStartLoBare,\,\valStartHiBare]\unit{h}$: at this value of $\Deff$, a start at once
	lies only $\valStartZeroBelowBare$ units below the fit with the best start time, below this threshold. These two
	readings, a start at once excluded on the line defect but not on the bare
	steel, hold for every lower bound $\varrho$ of the scatter between $0.20$ and $0.35$: a %
	start at once then lies $\valRhoStartBareMin$ units below on the bare steel, and $\valRhoStartLineMin$ to
	$\valRhoStartLineMax$ units on the line defect. On the
	intact coating, $t_0\in[\valStartLoIntact,\,\valStartHiIntact]\unit{h}$, a range that extends past the first detection at $17\unit{h}$; this type is discussed in Section~\ref{sec:intact}. %
	
	The raw maps show the late start of the line defect directly.
	Figure~\ref{fig:onset} shows the potential drop on two specimens with a
	line defect around their first map with hydrogen, computed with respect to
	the maps recorded before the humidity was raised. We characterize each map
	by the $99.9$th percentile of its drop, which discards isolated pixels. %
	On the first specimen, this drop is $\valOnsetLineFirstDropBefore\unit{mV}$
	in the map started at $\valOnsetLineFirstBefore\unit{h}$, and
	$\valOnsetLineFirstDropAfter\unit{mV}$ in the next one, started at
	$\valOnsetLineFirst\unit{h}$. On the second, it rises from
	$\valOnsetLineSecondDropBefore$ to $\valOnsetLineSecondDropAfter\unit{mV}$
	between the maps started at $\valOnsetLineSecondBefore$ and
	$\valOnsetLineSecond\unit{h}$. In both cases, the hydrogen spot appears
	between two maps, close to its full strength, and the earlier map shows no
	signal at the later spot above a noise level, three times the median of
	this drop over the maps recorded before the humidity was raised. The third
	specimen with a line defect, not shown, has an early signal, but it lies
	away from the later spot and does not grow. On bare steel, the first maps
	with hydrogen start between $\valOnsetBareFirstMin$ and
	$\valOnsetBareFirstMax\unit{h}$. The records of the experiments round
	the earliest of these times to $7\unit{h}$, the value used %
	in the rest of the paper. On one specimen, an earlier map shows a
	drop above the noise level at the later spot, but the next map shows less;
	the maps thus do not separate a late start from a slow rise on this type
	either.
	
	The delay before hydrogen appears on the exit face is thus set by the
	entry, and not by the diffusion through the sheet. At this value of
	$\Deff$, the time lag of a sheet under an entry flux,
	$L_{\mathrm s}^2/(2\Deff)$, is only $\valLagPermHours\unit{h}$. Two
	processes absent from the model would also delay the first signal:
	irreversible traps, to which a lag of about $35\unit{min}$ was attributed %
	in~\cite{machackova_coupling_2025}, and oxygen reduction on the exit face,
	which can consume part of the hydrogen before it is
	detected~\cite{rudomilova_hydrogen_2025}. Both would add to the delay, so
	that the fitted start times are upper bounds on the start of the entry.
	This reading rests on the permeation value of $\Deff$: with a slower
	steel, part of the delay would come from the diffusion through the sheet
	(Remark~\ref{rem:at_once}).
	
	These start times have a simple reading in terms of the corrosion of the
	entry side. Hydrogen enters where a small, occluded volume of electrolyte under
	zinc corrosion products at the zinc/steel boundary has become acidic and rich
	in chloride, while the zinc keeps the steel at a negative potential~\cite{rudomilova_hydrogen_2025}. On the $2\unit{mm}$ defect, zinc %
	corrosion products covered the entry site already after the drying of the
	droplet, that is, before the humid exposure~\cite{rudomilova_hydrogen_2025}:
	the cell exists at $t=0$, and the entry starts at once. In~\cite{machackova_coupling_2025}, the start of the entry was estimated
	as the time of detection minus the time of diffusion through the sheet, on a galvanized press-hardened steel
	under immersion. There, hydrogen entered through cracks in the coating
	within an hour of the start of corrosion. We suggest that the
	same holds for the $0.5\unit{mm}$ defect: as the droplet dries, its last liquid stays %
	in the small recess of the defect, in contact with both the zinc wall and
	the steel at its bottom. On the line defect, photographs of the entry side taken after the drying show the dried deposit on the groove, but no zinc corrosion products at the zinc/steel boundary (Supplementary Material, Section~S10). The cell must then form during the humid exposure, which takes
	hours. On bare steel, a pit must form and acidify before hydrogen evolution
	starts~\cite{rudomilova_hydrogen_2025, rudomilova_hydrogen_2021}, which also takes hours. This reading
	is consistent with these photographs and with the photographs of the entry side
	in~\cite[Fig.~3]{rudomilova_hydrogen_2025}.
	
	The start time also limits what the measurements say about
	$\DZn$, in the same way as for $\Deff$ in Section~\ref{sec:profile}. A fast
	zinc can be compensated by a later start of the entry (Section~\ref{sec:intact}). A slow zinc cannot,
	since the entry cannot start before $t=0$: hydrogen would reach the steel
	too late even with an entry at once. The diffusivity of the coating is
	therefore bounded from below only. 
	
	In the sum of the log-likelihoods of the three types where hydrogen crosses
	the coating, the lowest value of the grid, $\DZn = 5\times10^{-17}\unit{m^2\,s^{-1}}$, lies %
	$\valDZnLowGapPerm$ units below the best of the six at the permeation value of $\Deff$, and
	$\valDZnLowGapKeptMin$ to $\valDZnLowGapKeptMax$ units below for every $\Deff$ from $10^{-11}$ to $3\times10^{-10}\unit{m^2\,s^{-1}}$; %
	beyond the threshold of $1.92$ units, it is excluded, and the other five values are not. The lower bound on $\DZn$ %
	thus lies between $5\times10^{-17}$ and $10^{-16}\unit{m^2\,s^{-1}}$. From %
	above, the measurements do not bound $\DZn$: the largest value of the grid,
	$10^{-14}\unit{m^2\,s^{-1}}$, lies at most $\valDZnHighGapKeptMax$ units %
	below the best value at every $\Deff$ from $10^{-11}$ to %
	$3\times10^{-10}\unit{m^2\,s^{-1}}$. Above about $10^{-15}\unit{m^2\,s^{-1}}$, %
	hydrogen crosses the coating within hours, and a faster zinc hardly
	changes the curves. The value $1.5\times10^{-15}\unit{m^2\,s^{-1}}$ used %
	in~\cite{rudomilova_hydrogen_2025}, measured in~\cite{cao_diffusion_2002}
	on electroplated zinc, lies in this range and is not excluded either.
	
	The rise times describe how fast the entry reaches its full strength
	once it has started. On the $2\unit{mm}$ %
	defect, $\tau_a = \valRiseLargeCircle\unit{h}$, and the entry is nearly complete within a day. On the
	bare steel, the line defect and the $0.5\unit{mm}$ defect, $\tau_a$ is %
	$\valRiseBare$, $\valRiseLine$ and $\valRiseSmallCircle\unit{h}$, and the entry keeps growing over a large part of
	the record. Since $m$ is the total amount on the exit face, a growing entry
	may also be an entry that spreads over more sites at a constant local
	strength. On the intact coating, $\tau_a = \valRiseIntact\unit{h}$, about $\valRiseIntactRecordRatio$ times the duration of the record. The entry then
	grows almost linearly in time and reaches only $\valPhiHundredIntact$ of its asymptotic
	value at the end of the record. For such an entry, the measurements fix
	its growth rate $q/\tau_a$, and thus the flux reached at a given time, but
	not $q$ and $\tau_a$ separately. A short rise time fits an entry site that
	is in place from the start, as the cell under the corrosion products of the
	$2\unit{mm}$ defect. A long one fits an entry that spreads as corrosion %
	proceeds. On the intact coating, part of this slow growth also comes from
	the average over specimens on which hydrogen appears at different times
	(Section~\ref{sec:experiment}).
	
	The magnitude of the entry is contained in the scale $\alpha_j$,
	together with the exit coefficient and the conversion of the SKP signal
	(Remarks~\ref{rem:amplitude} and~\ref{rem:biot}). The exit faces of all
	the types are prepared in the same way (Section~\ref{sec:experiment}), so
	that the exit coefficient and the conversion are expected to be the same.
	The scales of the
	specimen types are nevertheless not compared across all the types, for two reasons. First, the size of the amounts depends on how the maps are
		processed. The amount~\eqref{eq:hydrogen_amount} counts only the area
		where the potential drop exceeds the lowest band limit, and this limit
		differs from specimen to specimen. The totals of the raw maps
		(Remark~\ref{rem:bands}) do not use this limit, but each of them is
		matched to the amounts of its type with its own scale, which absorbs any
		difference in size. These totals therefore
		confirm how the amounts of each type change in time, but not whether the
		sizes of the amounts can be compared from one type to another.
	Second, the record of bare steel ends at $52\unit{h}$, so that a %
	comparison at later times would rest on the fitted curve alone. Section~\ref{sec:intact} compares the intact
	coating with the $2\unit{mm}$ defect: their records both extend to about $\valLargeCircleLastHour\unit{h}$, their measured ratio is also given with the totals of the raw maps, %
	and on both the fitted entry hardly depends on where hydrogen enters
	(Remark~\ref{rem:distribution}). The largest
	potential drops of~\cite[Table~2]{rudomilova_hydrogen_2025} compare the
	types without the model: $\valPeakDropLine\unit{mV}$ on the line defect, against
	$\valPeakDropSmallCircle$, $\valPeakDropLargeCircle$, $\valPeakDropIntact$ and $\valPeakDropBare\unit{mV}$ on the $0.5\unit{mm}$ %
	and the $2\unit{mm}$ defects, the intact coating and the bare steel. The line %
	defect, where the reading above places an occluded acidic cell at the
	zinc/steel boundary, has by far the strongest local entry. On the intact
	coating, the largest drop is close to that on bare steel, and hydrogen
	appears late and at scattered times, from $17$ to $34\unit{h}$ on the %
	specimens of this type.

	\begin{remark}[Entry at once]\label{rem:at_once}
		If the entry starts at once on every specimen type, the profile has its
		maximum at $\Deff = \valDeffMaxLawB\unit{m^2\,s^{-1}}$ (Section~\ref{sec:profile}), $\valDeffRatioPermLawB$ times below the
		permeation value. The curves at this maximum also lie within the
		scatter, with $\sigma_j\in[\valMisfitLawBMin,\,\valMisfitLawBMax]$; see the dashed lines in
		Figure~\ref{fig:fit} and the last column of Table~\ref{tab:entry}. Their
		log-likelihood~\eqref{eq:loglik} is $\valLogLikDiffB$ units below that at the
		permeation value with a delayed entry. The delayed entry adds five start
		times, at the edge of their range for the entry at once, so that the rule
		of Section~\ref{sec:search} requires a gain of
		$\valLogLikThresholdFiveEdge$ units. The gain is below this threshold, so that the measured curves alone do not
		exclude a slow steel with an entry at once. With the weights of the uncertainty
		of the mean (Section~\ref{sec:search}), the gain is $\valSeGainB$ units, above this
		threshold, so that this reading depends on the weights. Two observations not used in the fit argue against a slow steel with an entry at once under both weights. First, the permeation measurement of the same steel, which
		gives a steel $\valDeffRatioPermLawB$ times faster. In a permeation test, the traps fill during
		charging, which raises the apparent diffusivity above that of a sheet with
		nearly empty traps; in~\cite{mallick_study_2021}, on another DP1000 steel, the apparent
		diffusivity varies with the charging current by a factor of about two, much
		less than $\valDeffRatioPermLawB$. For the steel studied here, the value was obtained from decay
		transients after a first charging, at current densities low enough not to
		change it~\cite{rudomilova_effect_2020}. Second, although only indicatively (Section~\ref{sec:entry}), the first
		detection on the $0.5\unit{mm}$ defect: it is predicted at %
		$t=\valDetectLawBSmallCircle\unit{h}$, whereas the first map with hydrogen covers
		$t\in[\valDetectMeasFromSmallCircle,\,\valDetectMeasToSmallCircle]\unit{h}$. Conversely, an
		entry at once with the permeation value predicts hydrogen more than one
		map duration too early on the bare steel, at $t=\valDetectPermBBare\unit{h}$ instead of
		$[\valDetectMeasFromBare,\,\valDetectMeasToBare]\unit{h}$, and on the intact coating, at $t=\valDetectPermBIntact\unit{h}$
		instead of $[\valDetectMeasFromIntact,\,\valDetectMeasToIntact]\unit{h}$. An entry that starts at once on every type
		thus requires a steel much slower than measured by permeation, and even
		then appears to miss the first detection on the $0.5\unit{mm}$ defect. %
	\end{remark}
	
	\begin{remark}[Leaving out one specimen type]\label{rem:loo}
		In the spirit of the blocked cross-validation of~\cite{roberts_cross_2017},
		we remove one specimen type from~\eqref{eq:loglik}, maximize it over the
		grid~\eqref{eq:grid} for the other four with a delayed entry, and compute
		the misfit of the removed type with its own start time, rise time and
		scale. In each of the five cases, the other four types reach their maximum
		at the largest value of the grid, $\Deff = \valLooDeff\unit{m^2\,s^{-1}}$,
		and the misfit of the removed type stays within the scatter, between
		$\valLooMin$ and $\valLooMax$. The test is weak, since only $\Deff$ and
		$\DZn$ pass from four types to the fifth and $\Deff$ is not bounded from
		above, but it shows that no specimen type contradicts the others.
	\end{remark}
	
	\subsection{Entry on the intact coating}
	\label{sec:intact}
	
	On the intact coating, hydrogen reaches the steel either by diffusion
	through the zinc, as assumed in~\eqref{eq:model_zn}, or where corrosion has
	opened the coating down to the steel. Through-coating pits were observed in
	cross-sections of these specimens after $90\unit{h}$ of exposure, but not %
	after $20\unit{h}$~\cite{rudomilova_hydrogen_2025}. We fit the measured %
	amounts with each path, at the permeation value $\Deff =
	1.3\times10^{-10}\unit{m^2\,s^{-1}}$. Both fit equally well, so that we %
	compare them through the entry that each one needs: first when it starts,
	then how much hydrogen enters.
	
\begin{figure}[t]
		\centering
		\includegraphics[width=\textwidth]{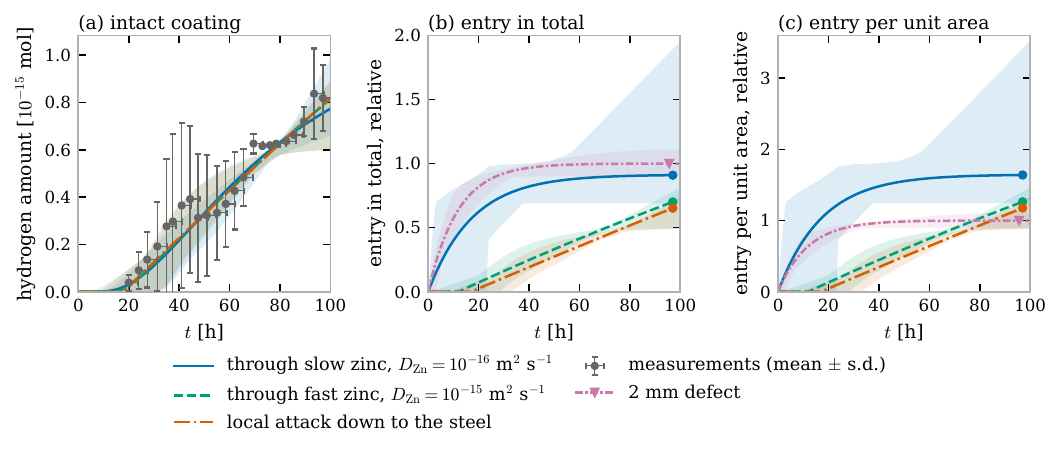}
		\caption{Intact coating at the permeation value $\Deff =
			1.3\times10^{-10}\unit{m^2\,s^{-1}}$, measured amounts. (a) Hydrogen %
			amount on the exit face: measurements as in Figure~\ref{fig:fit}, and
			fits with diffusion through the zinc, $\DZn = 10^{-16}$ (slow) and %
			$10^{-15}\unit{m^2\,s^{-1}}$ (fast), and with local attack, computed with %
			the step response of the bare steel. (b) Total entry and (c) entry per
			unit area of the entry region, divided by those of the
			$2\unit{mm}$ defect at $100\unit{h}$. Lines are solid up to the last map %
			of the type (symbol) and dotted after it. Shaded: fits within
			$\valThresholdTwo$ units of the best, start and rise times varying;
			the bands reach zero before the start time.}
		\label{fig:intact}
	\end{figure}

	For diffusion through the zinc, we fit the step response of the intact
	coating with two values of $\DZn$: the smallest value of the grid that the
	coated types do not exclude, $10^{-16}\unit{m^2\,s^{-1}}$, called the slow %
	zinc, and $10^{-15}\unit{m^2\,s^{-1}}$, called the fast zinc %
	(Section~\ref{sec:entry}). For local attack, hydrogen enters the steel at the
	bottom of pits, without crossing the zinc. We describe it with the step
	response of the bare steel, whose entry region is the same disc under the
	deposit, on the steel. By Remark~\ref{rem:distribution}, an entry through a
	few pits in this disc gives the same hydrogen content of the exit face as an
	entry spread over the disc, so that the position of the pits does not
	matter. The step response of the $2\unit{mm}$ defect, the other type where %
	hydrogen enters the steel directly, has the same shape within
	$\valIntactLocalShapeDiff\,\%$ of its peak and gives the same fit.
	Figure~\ref{fig:intact}(a) shows the three fits. Their
	misfits~\eqref{eq:sigma} are $\valIntactMisfitSlowZn$ for the slow zinc,
	$\valIntactMisfitFastZn$ for the fast zinc and $\valIntactMisfitLocal$ for
	local attack, all well within the scatter: the exit face alone does not
	tell the two paths apart. A still faster zinc, $\DZn = 3\times10^{-15}$ or %
	$10^{-14}\unit{m^2\,s^{-1}}$, gives the same fit as local attack: the %
	misfits differ by at most $\valIntactFasterZnMisfitDiff$, and the entries
	at $100\unit{h}$ by at most $\valIntactFasterZnEntryDiff\,\%$, since hydrogen %
	then crosses the coating within a few hours. %
	
	The start of the entry follows from the delay in the zinc and from the first
	detection, at $17\unit{h}$ on the earliest specimen; see %
	Figure~\ref{fig:intact}(b). Through the slow zinc, hydrogen needs about
	$\valZnFillHoursSlow\unit{h}$ to cross the $7\unit{\mu m}$ coating, its time %
	lag $(7\unit{\mu m})^2/(2\DZn)$ (Section~\ref{sec:equations}). To reach the exit %
	face by $17\unit{h}$, the entry must then start early: the best start %
	time is $t_0=0$, and starts after $\valIntactStartHiSlowZn\unit{h}$ are
	excluded. Through the fast zinc, the time lag is only
	$\valZnFillHoursFast\unit{h}$, and local attack has none. Hydrogen then
	reaches the exit face within hours of the start of the entry, so that the
	entry must start late: at $t_0 = \valIntactStartFastZn\unit{h}$, with $t_0
	\in [\valIntactStartLoFastZn,\,\valIntactStartHiFastZn]\unit{h}$, for the
	fast zinc, and at $t_0 = \valIntactStartLocal\unit{h}$, with $t_0 \in
	[\valIntactStartLoLocal,\,\valIntactStartHiLocal]\unit{h}$, for local attack.
	For these two paths, an entry that starts at once is excluded by the maps.
	Under local attack, $t_0$ is the time at which hydrogen starts to
		enter through the pits. The first pit may reach the steel earlier, since
		exposed steel does not necessarily take in hydrogen at once: at the line
		defect, the steel is exposed from the beginning, yet the entry starts only
		about $\valStartLine\unit{h}$ after the humidity is raised. The fitted
		$t_0$ therefore does not date the arrival of the pits at the steel; it
		only says that they arrived at $t_0$ or before.
	Fitted with $t_0=0$, the fast zinc and local attack bring hydrogen to the
	exit face at $\valIntactDetectAtOnceFastZn$ and
	$\valIntactDetectAtOnceLocal\unit{h}$, respectively (predicted first
	detection, Section~\ref{sec:entry}), whereas no map before $17\unit{h}$ %
	showed hydrogen. A start of local attack at %
	$\valIntactStartLoLocal\unit{h}$ or later does not contradict the absence of pits in the
	cross-sections after $20\unit{h}$: early pits may be too small to be %
	found~\cite{rudomilova_hydrogen_2025}, and the cross-sections cover only
		two planes through the corroded zone, so that they may miss pits elsewhere
		under the deposit. The specimens also differ from one another: on one
		of the three mapped specimens, hydrogen first appears only at
		$34\unit{h}$, so that on a similar specimen no pit need have reached the %
		steel by $20\unit{h}$. The start time thus separates the %
	slow zinc from the two other fits, but not the fast zinc from local
	attack.
	
	We now compare how much hydrogen enters, taking the $2\unit{mm}$ defect as %
	the reference: its record also
	extends to about $\valLargeCircleLastHour\unit{h}$. Directly
	from the measurements, the hydrogen amount~\eqref{eq:hydrogen_amount} on the intact coating at
	$\valIntactLastHour\unit{h}$ is $\valIntactMeasRatioLast$ of that on the
	$2\unit{mm}$ defect at $\valLargeCircleLastHour\unit{h}$, and between %
	$\valIntactMeasRatioLastRawLo$ and $\valIntactMeasRatioLastRawHi$ with the
	totals of the raw maps of Remark~\ref{rem:bands}. Earlier, at the peak of
	the $2\unit{mm}$ defect at $\valLargeCirclePeakHour\unit{h}$, the same ratio %
	is only $\valIntactMeasRatioPeak$, in line with~\cite{rudomilova_hydrogen_2025},
	where the intact coating shows the lowest entry of the coated types. The
	amount on the $2\unit{mm}$ defect rises early and then levels off, whereas %
	that on the intact coating keeps rising until the end of the record.
	
	These ratios compare what reaches the exit face, which follows the entry
	only after the delays through the coating and the steel. The fits give the
	entry itself, and we compare the entries next. Where hydrogen enters is
	known on neither type. On one of the two specimens with a $2\unit{mm}$ %
	defect, the first map with hydrogen is ring-shaped, which places the entry
	at the rim of the defect; on the intact coating, hydrogen may enter at a few
	pits. The model spreads the entry uniformly over its entry region: the disc
	under the deposit on the intact coating, of area
	$\valIntactAreaModel\unit{mm^2}$, and the defect including its zinc wall on
	the $2\unit{mm}$ defect, of area $\valLargeCircleAreaModel\unit{mm^2}$. %
	As for the pits above, this choice does not change the fitted total entry
	into the steel (Remark~\ref{rem:distribution}), and we compare the totals.
	At $100\unit{h}$, the total entry of the intact coating is %
	$\valIntactTotalFastLo$ to $\valIntactTotalFastHi$ times that of the
	$2\unit{mm}$ defect for the fast zinc and for local attack; see %
	Figure~\ref{fig:intact}(b). The ranges collect the fits whose start and
	rise times keep the log-likelihood within $\valThresholdTwo$ units of the
	best one. The slow zinc needs a larger entry than the two others,
	$\valIntactTotalSlowLo$ to $\valIntactTotalSlowHi$ times that of the
	$2\unit{mm}$ defect. Per unit area of %
	the entry regions, these ratios become $\valIntactPerAreaFastLo$ to
	$\valIntactPerAreaFastHi$ and $\valIntactPerAreaSlowLo$ to
	$\valIntactPerAreaSlowHi$; see Figure~\ref{fig:intact}(c). They are larger
	because the region of the intact coating is the smaller one, and they would
	change with the regions, unlike the totals. Whatever the path, the intact
	coating thus takes in, by the end of the record, about half or more of the
	hydrogen that enters the $2\unit{mm}$ defect. %
	
	In tests in aqueous solutions and in wet--dry cycles, an intact zinc coating
	takes in little hydrogen. In~\cite{sakairi_effect_2016}, no significant
	permeation current was measured through a zinc coating without a scratch,
	and its entry efficiency, the ratio of the permeation current to the
	hydrogen generation current, was about $0.02\,\%$, against about $1\,\%$ on %
	steel with the zinc ground off; the ground steel, not coupled to zinc,
	produced too little hydrogen for a measurable permeation either. Hydrogen entered once the steel under the
	coating was exposed, or once the zinc dissolved
	sacrificially~\cite{tada_hydrogen_2016, kitahara_assessment_2019}. Diffusion
	through the zinc would thus require the surface of the intact zinc, which is
	not coupled to exposed steel, to take in about half or more of the hydrogen
	taken in by the galvanically coupled steel of the $2\unit{mm}$ defect, %
	whereas in~\cite{sakairi_effect_2016} its efficiency was fifty times lower
	than that of steel. Local attack down to the steel, observed after
	$90\unit{h}$~\cite{rudomilova_hydrogen_2025}, exposes steel that is then %
	coupled to the surrounding zinc, as at a defect, and provides such an entry.
	It is also consistent with the late start, once the attack has reached the
	steel, and with an entry that keeps growing, as the attacked area grows;
	these two features, however, fit the fast zinc as well. In our reading,
	local attack is therefore the more likely path. The preference thus rests
	on two facts together: the fits show that the intact coating takes in a
	large share of the hydrogen of a defect, and the tests cited above show
	that intact zinc takes in little. Hydrogen produced on the zinc itself cannot be excluded. On
	rolled zinc exposed at $85\,\%$ relative humidity, hydrogen evolution carried %
	$7\,\%$ of the cathodic current, and the zinc absorbed %
	hydrogen~\cite{machackova_respirometry_2024}. In anodic spots on the zinc,
	the electrolyte may also acidify and supply the protons, and a similar
	entry into scribed and intact zinc coatings in NaCl solution has been
	reported; see the discussion in~\cite{rudomilova_hydrogen_2025}. Finally,
	this reading does not rest on the permeation value of $\Deff$. At $\Deff =
	3\times10^{-11}\unit{m^2\,s^{-1}}$, four times smaller and not excluded by the %
	profile of Section~\ref{sec:profile}, the best fits of the three paths give
	a total entry of the intact coating at $100\unit{h}$ of %
	$\valIntactTotalDeffThreeLo$ to $\valIntactTotalDeffThreeHi$ times that of
	the $2\unit{mm}$ defect. %
	
	\FloatBarrier
	\subsection{\texorpdfstring{Significance of the model and outlook}{Significance of the model and outlook}}
	\label{sec:outlook}
	
	The calibrated model separates two delays that an SKP record mixes: the
		time that the corrosion of the entry side needs before it produces hydrogen,
		and the time that hydrogen needs to diffuse through the steel. This
		separation matters for the assessment of hydrogen embrittlement. The usual
		assumption is that the entry starts as soon as the surface is wetted. Under
		this assumption, the best fit of the SKP records needs an effective
		diffusivity $\valDeffRatioPermLawB$ times smaller than the permeation value
		of the same steel (Remark~\ref{rem:at_once}). If the permeation value
		holds, a transport computation with this smaller value would make hydrogen diffuse through the steel
		$\valDeffRatioPermLawB$ times too slowly. With the permeation value, the delay is that of the
		corrosion, and the model returns the time course of the entry for each
		state of the coating, in relative units. With one absolute measurement,
		discussed below, it becomes the input that an assessment of embrittlement
		needs.
	
	Two features of the approach carry over to other coatings, steels and
		exposures. First, since the computed signal is linear in the entry flux,
		one full-solver simulation per value of the bulk parameters gives the
		response to every time course of the entry. Any record of the hydrogen that
		leaves a sheet under an unknown entry, an SKP map or a permeation current,
		can thus be fitted with the full solver, the surrogate serving only to
		locate the region of the good fits. Second, before any value is quoted,
		the profile of the log-likelihood shows which parameters such a record can
		determine. Here, it determines only the effective diffusivity of the steel,
		and only from below; it does not determine the lattice diffusivity or the
		trap parameters.
	
	The approach has the following limitations. (i) The entry is fitted,
		not measured: on bare steel, a late start and a slow rise of the entry give
		the same exit-face signal, and on the intact coating, the start of the
		entry and the diffusion through the zinc cannot be separated. (ii) The SKP
		signal is relative, so that the hydrogen content is known only up to the
		scale $\alpha_j$. (iii) Late in the record, when the hydrogen spot reaches
		the edge of the map, the reference area of the potential itself holds
		hydrogen, and the late amounts depend on how the maps are processed
		(Supplementary Material, Section~S7). (iv) The lattice
		diffusivity, the trapping ratio and the trapping rate cannot be identified
		separately from the exit face. (v) The entry is imposed as a flux, uniform
		over the zinc and the steel of the entry region, which matters on the line
		and the $0.5\unit{mm}$ defects. (vi) The permeation value comes from a test %
		in which the traps fill during charging, and may overestimate the
		effective diffusivity of the sheets studied here. (vii) The replicate
		scatter rests on two or three specimens, which made the lower
		bound~\eqref{eq:floor} necessary. (viii) The signal is taken to follow the
		exit flux without delay, so that the slow recovery of the oxide is
		neglected (Remark~\ref{rem:oxide}).
	
	Because the measurements analysed here come from a published study that was not
	designed for this calibration, each of these limitations calls for a specific experiment. Mapping the entry
		side and the exit side at the same time, as proposed
		in~\cite{rudomilova_hydrogen_2025}, or coupling the corrosion measurement with
		permeation as in~\cite{machackova_coupling_2025}, would measure when the entry
		starts; keeping the droplet wet before drying would test the reading of the
		start times proposed here. Coatings of different thickness would separate
		diffusion through the zinc, whose delay grows with the square of the
		thickness, from corrosion through it, and cross-sections of the intact
		coating between $20$ and $90\unit{h}$ would show when local attack reaches %
		the steel. A reference area for the potential
		beyond the reach of the hydrogen spot would make the late record independent of the processing of the maps. An electrochemical permeation
		measurement~\cite{devanathan_adsorption_1962} on the same specimens would
		provide the exit flux in absolute units, and, through the model, the entry
		fluxes in absolute units, which the scale $\alpha_j$ leaves open. Respirometry measures the hydrogen produced by
		corrosion; coupled with permeation as in~\cite{machackova_coupling_2025},
		it would give the fraction of this hydrogen that enters the steel. Thermal
		desorption would give the trap
		population. Future work also includes the extension of~\eqref{eq:model_ct} to
		saturable traps and the coupling of the calibrated hydrogen field with a
		phase-field description of fracture~\cite{martinez-paneda_phase_2018,
			kristensen_applications_2020}. When the traps fill up, the model is no
		longer linear in the entry flux, and the step responses can no longer be
		combined. Today, the surrogate only finds the region of the good fits,
		and every misfit is then computed with the full solver, so that the error
		of the surrogate never enters a misfit. With saturable traps, each time
		course of the entry would need its own simulation, too many for the full
		solver, and the misfits would come from the surrogate itself. The error of
		the surrogate, now comparable with the replicate scatter, would then
		enter every misfit, so that it must first fall well below this scatter.

	\section{Conclusions}
	\label{sec:conclusions}
	
	A diffusion--trapping model was calibrated against scanning Kelvin probe
		measurements of the hydrogen that atmospheric corrosion drives through
		zinc-coated DP1000 sheets, for five states of the entry side. The main
		findings are the following.
		{\renewcommand{\labelenumi}{(\theenumi)}
			\begin{enumerate}
				\item The model is solved with a dG method that remains accurate
				although the diffusivities of zinc and steel differ by several decades.
				A sparse-grid surrogate locates the region of the good fits, and every
				reported fit is then computed with the full solver. The SKP maps give
				only a lower
				bound on the effective diffusivity of the steel, $\Deff >
				\valDeffLowerBound\unit{m^2\,s^{-1}}$, and we take its value from a
				permeation test on the same steel, $1.3\times10^{-10}\unit{m^2\,s^{-1}}$, %
				which lies above this bound. With this value, one set of
				transport parameters of the steel and of the zinc, with its own entry
				for each type, reproduces all five specimen types, from the intact coating to bare steel, within the scatter between
				replicates. The model thus separates the entry of hydrogen
				from its transport through the steel, and turns SKP maps of the exit
				face into the start and the rise of the hydrogen at the entry side. The same approach can be
				applied to other coatings, defects and atmospheric exposures.
				\item The delay before hydrogen appears on the exit face is dominated by the corrosion of the entry side, not
				by diffusion through the steel: with the permeation value, the time lag of
				the sheet (i.e., the time that hydrogen needs to cross it) is only
				$\valLagPermHours\unit{h}$. 
				\item The entry depends on the state of the coating. It starts at once at
				circular coating defects, but about $\valStartLine\unit{h}$ after the
				humidity is raised at a line defect, where the maps show hydrogen appearing abruptly
				between two maps. On bare steel, a late start and a slow rise of the entry
				fit equally well.
				\item An initially intact zinc coating does not prevent hydrogen uptake
				under a chloride deposit: within $100\unit{h}$, it takes in about half or %
				more of the hydrogen taken in by a $2\unit{mm}$ coating defect. Since %
				intact zinc takes in little hydrogen in solution and wet--dry tests
				(Section~\ref{sec:intact}), local attack of the
				coating down to the steel is the more likely path, with a fitted start of the entry $\valIntactStartLoLocal$ to $\valIntactStartHiLocal\unit{h}$ after the humidity is raised.
		\end{enumerate}}
		\noindent Although it is preliminary and rests on a few specimens of one steel,
		this calibration has a practical implication. If the permeation value holds,
		hydrogen crosses the sheet in $\valLagPermHours\unit{h}$, whereas the hydrogen
		entry starts up to $\valIntactStartHiLocal\unit{h}$ after the humidity is raised,
		depending on the state of the coating. When hydrogen builds up in the steel is
		thus set by the hydrogen entry, not by diffusion through the steel, so the prime
		factor for the hydrogen uptake in service is the control of the coating defects
		and of the local attack that start the hydrogen entry. Excluding major changes
		to the microstructural phases, the control of the coating defects is likely to
		have a larger effect than limited microstructural changes that affect the
		diffusivity, which change mainly the hydrogen content.

		\noindent For zinc-coated high-strength steel corroding in the atmosphere,
		it is the entry of hydrogen, set by the corrosion of the coating, that
		must be measured and modelled to assess the risk of embrittlement.
	
	\section*{CRediT authorship contribution statement}
	\textbf{Stefano Piccardo:} Conceptualization, Methodology, Software,
	Formal analysis, Visualization, Supervision, Writing -- original draft,
	Writing -- review \& editing. \textbf{Rafel Perell\'o i Ribas:}
	Methodology, Software, Writing -- review \& editing. \textbf{Darja
	Rudomilova:} Investigation, Data curation, Writing -- review \& editing.
	\textbf{Tom\'a\v{s} Pro\v{s}ek:} Resources, Supervision, Writing --
	review \& editing. \textbf{Ivan S. Cole:}
	Supervision, Writing -- review \& editing.
	
	\section*{Declaration of competing interest}
	The authors declare that they have no known competing financial interests
	or personal relationships that could have appeared to influence the work
	reported in this paper.

	\section*{Declaration of generative AI and AI-assisted technologies in the manuscript preparation process}
	During the preparation of this work the authors used Claude (Anthropic) in
	order to assist with writing the text and the code. After using this
	tool, the authors reviewed and edited the content as needed and take full
	responsibility for the content of the published article.

	\section*{Acknowledgements}
	The authors thank RMIT Europe for supporting this work.  The authors also acknowledge the computing resources of the
	RMIT AWS Cloud Supercomputing hub (RACE).
	
	\bibliographystyle{unsrtnat}

\end{document}